\documentclass[11pt,a4paper]{article}
\usepackage{amsmath,amssymb,mathtools}
\usepackage{booktabs,array}
\usepackage{graphicx}
\usepackage{tikz}
\usepackage{pgfplots}
\usepackage{subcaption}
\usepackage[section]{placeins}
\usepackage[final]{changes}
\usepackage{comment}
\usepackage[noblocks]{authblk}

\newcommand{\bvec}[1]{\boldsymbol{#1}}
\newcommand{\bsigma}{\boldsymbol{\sigma}}
\newcommand{\bs}{\boldsymbol{s}}
\newcommand{\bd}{\boldsymbol{d}}
\newcommand{\bg}{\boldsymbol{g}}
\newcommand{\bv}{\boldsymbol{v}}
\newcommand{\bn}{\boldsymbol{n}}

\newcommand{\dev}{\operatorname{dev}}

\newcommand{\Dmat}{\mathrm{D}}
\newcommand{\Dt}{\Dmat_t}
\newcommand{\dd}{\mathrm{d}}

\newcommand{\Pe}{\mathsf{Pe}}

\newcommand{\gammadot}{\dot{\gamma}}
\newcommand{\nbar}{\bar{n}}

\newcommand{\keywords}[1]{\par\noindent\textbf{Keywords:} #1\par}

\title{Asymptotic thermoplastic singular fields in laser additive manufacturing}

\author[1,2]{Ignacio Romero}
\author[3,4]{Michael Ortiz}

\affil[1]{Dept. of Mechanical Engineering, Universidad Politécnica de Madrid,
  Jos\'{e} Guti\'{e}rrez Abascal, 2, 28006 Madrid, Spain}
\affil[2]{IMDEA Materials Institute, Eric Kandel 2, 28096 Getafe, Madrid, Spain}

\affil[3]{Division of Engineering and Applied Science, California Institute of
    Technology, 1200 E. California Blvd., Pasadena,
    91125, CA, USA}

\affil[4]{Centre Internacional de M\`etodes Num\`erics en Enginyeria (CIMNE), Universitat Polit\`{e}cnica de Catalunya,
    Jordi Girona, 1, Barcelona, 08034, Spain}

\begin{document}
\maketitle

\begin{abstract}
\sloppy
This paper develops local similarity solutions for a moving laser heat source in a power-law,
rate-sensitive, thermally softening, incompressible-plastic solid. The formulation separates the
temperature field, controlled asymptotically by nonlinear heat conduction, from the quasi-static
mechanical and plastic-work fields driven by the moving source. Closed-form scaling exponents are obtained for three-dimensional point-source and two-dimensional line-source geometries, including the logarithmic special case of Fourier conduction in two dimensions. The resulting boundary-layer equations provide compact estimates of stress and plastic-work singularities near the laser track, identify when thermal softening regularizes the stress field, and furnish reduced benchmark problems for finite-element and process-scale models of residual stress in metal additive manufacturing.  Reproducible programs are supplied as supplementary material.
\end{abstract}


\section{Introduction}
\label{sec:introduction}

Metal additive manufacturing processes such as laser powder-bed fusion (LPBF) and directed-energy
deposition (DED) build components through the repeated, localized melting and solidification of a
feedstock, layer upon layer, until the final geometry is reached. The thermal problem that underlies
this construction is complex: the heat source is small compared with the part, it scans at speeds
that are large compared with the rate at which heat can diffuse away, the transport properties of
the material change drastically with temperature, and the same material point is heated and cooled
many times over as neighboring tracks and layers are deposited. It is precisely these conditions
(large thermal strains, incompatible plastic deformation accumulated over many cycles, and the
ensuing distortion) that give rise to residual stresses in the finished part, defects, and possibly
failure. Residual stress is, for this reason, on the one hand a signature of the process itself and
on the other a design constraint that must be respected when qualifying additively manufactured components for service~\cite{MercelisKruth2006,King2015,DebRoy2018}. This double role explains why so much effort has gone, and continues to go, into understanding the thermal and mechanical fields in the immediate vicinity of the moving heat source.

The study of moving heat sources is not new. Its classical point of departure is Rosenthal's welding solution~\cite{Rosenthal1941}, later complemented by finite-element representations of the source such as the double ellipsoid of Goldak, Chakravarti and Bibby~\cite{Goldak1984}, which remain a standard tool in welding and additive manufacturing simulations to this day. Within additive manufacturing specifically, these ideas have been extended in several directions: toward powder-scale multiphysics descriptions of melt-pool flow and pore formation~\cite{Khairallah2016}, toward reduced-order printability estimates that trade physical detail for speed~\cite{Mukherjee2016}, and toward experimentally validated thermomechanical simulations of full LPBF builds~\cite{Denlinger2017}. Each of these models resolves, or at least parameterizes, a great many process-specific details, and this comes at a price: related work has shown just how sensitive the computed thermal histories are to the precise characterization of the laser power-density distribution and to whether convective transport within the melt pool is properly accounted for~\cite{ShuLew2021}.

Our objective in this article is complementary to that line of work. Rather than resolving the full multiphysics of the melt pool, we seek to isolate the local asymptotic structure of the thermoplastic boundary layer that surrounds a moving source. Working in this limit has a specific payoff: one obtains scaling exponents and reduced angular boundary-value problems that are, by construction, independent of any mesh or discretization, and that lay bare how heat transport, thermal softening, strain hardening and rate sensitivity each enter the field that precedes and controls the residual stress. The method we employ is adapted from the thermoviscoplastic boundary-layer and similarity framework introduced by Gioia and Ortiz~\cite{GioiaOrtiz1996}, who used the same power-law material structure to reduce a fully nonlinear boundary-layer problem to a system of angular ordinary differential equations; here we extend that framework to the three-dimensional, moving-source geometry relevant to additive manufacturing.

Three standard ingredients underlie the analysis that follows. First, close to the source the
thermal field is approximated by a nonlinear conduction balance driven by a prescribed source power,
so that the temperature problem can be treated, to leading order, on its own. Second, because we are
interested in the high-temperature, high-rate portion of the process, elastic strains are neglected
altogether, and plastic flow is taken to be volume preserving; elasticity is restored, in a
simplified form, only to estimate the residual stress as a postprocessing step. Third, the flow strength of the material is represented by an isotropically hardening $J_2$ power law that incorporates both thermal softening and rate sensitivity, a constitutive form closely related to those used in dynamic plasticity and in the study of adiabatic shear localization~\cite{BaiDodd1992}. It should be understood from the outset that the resulting solution is not, and is not meant to be, a substitute for a full elastoplastic build simulation. Its purpose is narrower: to supply a local driving field from which the residual stress subsequently develops, once the material cools and elastic constraint is restored.

\begin{figure}[ht]
\centering
\includegraphics[width=0.95\textwidth]{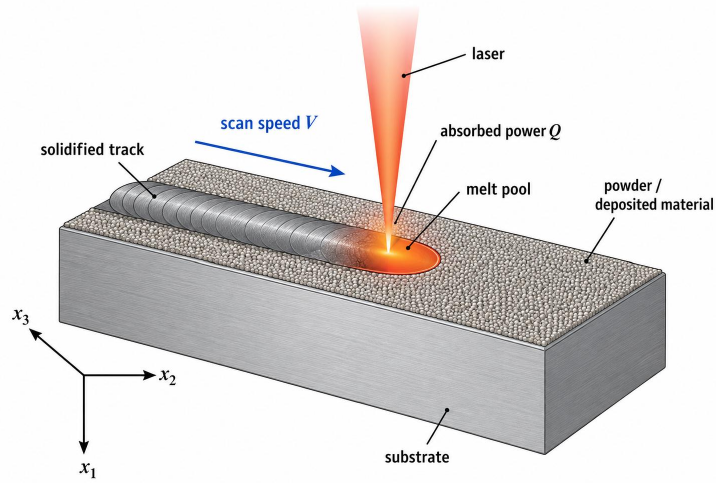}
\caption{Schematic of the laser additive manufacturing process. A moving laser deposits absorbed power $Q$ into the free surface, generating a melt pool and a trailing solidified track as the beam scans at speed $V$ along the $x_2$ direction. The depth direction is $x_1$ and the transverse direction is $x_3$.}%
\label{fig:process_schematic}
\end{figure}

It is useful to keep in mind a mechanical analogy. The singular fields obtained here play a role
much like that of the Hutchinson-Rice-Rosengren (HRR) fields of elastic-plastic fracture
mechanics~\cite{Hutchinson1968, RiceRosengren1968}: in both cases, the asymptotic field captures the
dominant outer structure of the problem near a concentrated driving agent (a crack tip there, a
moving heat source here) without attempting to resolve the physics of the core itself. And, again as
in HRR theory, this outer field is not an end in itself but a boundary condition for an inner
problem of higher physical fidelity. In the present case, that inner problem is set by the finite
beam and melt-pool scales, and it may need to resolve, in addition, melt convection, evaporation,
capillarity, phase change, and constitutive behavior more detailed than the power law adopted here.
Figures~\ref{fig:process_schematic} and~\ref{fig:geometry} depict, respectively, the simplified physical process we have in mind and the local three-dimensional idealization on which the analysis is built.

In this work, we study two idealized problems: first, we analyze the thermoplastic solution when the
laser source is assumed to be localized on a point; second, we study the 2D case that results from
assuming that the heat source is a line long enough to allow for a plain strain solution. In the
two-dimensional line source study, the angular problem admits a closed-form solution in which the
in-plane stresses vanish identically and the material flows under uniaxial stress along the line, in
compression ahead of the source and in tension behind it. For the three-dimensional point source,
the plastic work carried along the wake has a singularity whose amplitude depends on the direction
around the wake line; once this is accounted for, the angular problem can be solved numerically, and
the stress along the wake is found to be a biaxial tension parallel to the free surface.

An outline of the remainder of the article is as follows. Section~\ref{sec:governing} presents the
governing equations and the power-law constitutive model. The three-dimensional point source and the
two-dimensional line source are analyzed in Sections~\ref{sec:3d} and~\ref{sec:2d}, respectively,
including the numerical solution of the former and the closed-form solution of the latter.
Section~\ref{sec:rosenthal} compares the thermal fields with Rosenthal's solution and establishes
the range of process parameters in which the asymptotic fields apply.
Section~\ref{sec:residual_march} estimates the residual stress by integrating an
elastic-viscoplastic particle along the streamlines of the three-dimensional solution. The
implications for residual stress modeling are discussed in Section~\ref{sec:residual_implications},
\added{Section~\ref{sec:experiments} compares the trends predicted by the analysis with
experimental observations and collects some predictions that could be verified experimentally,}
and Section~\ref{sec:conclusions} summarizes the main findings. 

\section{Governing equations}
\label{sec:governing}

\added{We present in this section the equations that govern the thermomechanical problem. The
balance laws are introduced first, in Section~\ref{subsec:balance_laws}, followed by the
constitutive equations of the material, in Section~\ref{subsec:constitutive}, and by their power-law
form, in Section~\ref{subsec:power_laws}. The complete set of equations is collected in
Section~\ref{subsec:summary_governing}.}

\subsection{\added{Kinematics and balance laws}}
\label{subsec:balance_laws}

To describe the thermomechanical processes that take place during heating, it is convenient to adopt a Eulerian description, referred to a Cartesian frame that moves with the laser. This choice reflects the physics of the problem: it is the neighborhood of the source, not any fixed material point, that we wish to describe, and the source itself defines the only steady reference available. Let $\rho$ be the mass density, $\bv$ the spatial velocity, $\bs$ the deviatoric stress and $P$ the pressure, taken positive in tension, so that the Cauchy stress is $\bsigma=\bs+P\bvec{I}$. With this notation, momentum balance is expressed by the relation
\begin{equation}
\rho\left(v_{i,t}+v_j v_{i,j}\right)=s_{ij,j}+P_{,i} .
\label{eq:momentum}
\end{equation}
Here, and throughout the remainder of the article, a comma denotes differentiation with respect to
Cartesian coordinates and repeated indices are summed, following the standard convention.

As is customary, the total rate of deformation is introduced as the symmetric second-order tensor with Cartesian components
\begin{equation}
D_{ij}=\frac{1}{2}\left(v_{i,j}+v_{j,i}\right).
\end{equation}
The plastic response will only depend on the deviatoric part of this rate, calculated as
\begin{equation}
 d_{ij}=\dev D_{ij}=D_{ij}-\frac{1}{3}D_{kk}\delta_{ij},
 \quad d_{kk}=0 .
\label{eq:dev_rate}
\end{equation}

We henceforth assume that the entire volumetric part of the velocity gradient is supplied by thermal expansion, that is,
\begin{equation}
D_{kk}=v_{i,i}=\alpha\, \Dt T,
\quad \Dt T:=T_{,t}+v_iT_{,i},
\label{eq:thermal_dilatation}
\end{equation}
where $\alpha$ is the coefficient of thermal expansion and $D_t$ is the material time
derivative. This is not merely a simplifying assumption: it makes explicit, from the outset, that the pressure carries no elastic volumetric information. It is not given by a constitutive relation but is the reaction to the kinematic constraint~\eqref{eq:thermal_dilatation}, and it is determined, together with the deviatoric stress, by the balance of momentum.

\added{In view of Eq.~\eqref{eq:thermal_dilatation}, the balance of mass,
$\Dt\rho+\rho\,v_{i,i}=0$, gives $\Dt\rho=-\rho\,\alpha\,\Dt T$, so that the density only changes
through thermal expansion, $\rho=\rho_0\exp[-\alpha(T-T_0)]$, with $\rho_0$ the density at the
reference temperature~$T_0$. This variation amounts to a few percent over the whole temperature
range of the process, and we neglect it in what follows, taking $\rho$ to be constant.}

\added{The mechanical fields introduced so far must, of course, be coupled to the thermal problem,
and this is done through the balance of energy equation. In terms of the heat flux $\bvec h$, it
reads
\begin{equation}
\rho\,\bar{c}\,\Dt T=-h_{i,i}+\beta\, s_{ij}d_{ij},
\label{eq:energy}
\end{equation}
where $\bar{c}$ is the heat capacity and $\beta$ is the Taylor-Quinney
coefficient~\cite{TaylorQuinney1934,LieouBronkhorst2021}, which accounts for the fraction of plastic
work that is converted into heat. The deviatoric stress, the heat flux and the heat capacity are
given by the constitutive equations of the material, which we describe next.}

\subsection{\added{Constitutive equations}}
\label{subsec:constitutive}

We postulate that the mechanical behavior of the material is rigid-viscoplastic, that is,
purely plastic and rate dependent, and governed by the $J_2$ invariant alone, as is standard for
metals undergoing large plastic flow at high temperature. This behavior is conveniently described by
a plastic flow potential $\Delta$, a function of $(\bd,T,w)$, from which the deviatoric stress is obtained by differentiation,
\begin{equation}
 s_{ij}=\frac{\partial \Delta}{\partial d_{ij}}(\bd,T,w),
\label{eq:flow_potential}
\end{equation}
where the scalar variable~$w$ is the accumulated plastic work density,
\begin{equation}
 w(t)=\int_0^t s_{ij}d_{ij}\,\dd t .
\label{eq:work_def}
\end{equation}
In addition, we introduce the effective plastic strain rate and the effective shear stress,
\begin{equation}
\gammadot=(2d_{ij}d_{ij})^{1/2},
\quad
\tau=(s_{ij}s_{ij}/2)^{1/2} ,
\label{eq:effective_def}
\end{equation}
in terms of which the plastic work equation takes the compact form
\begin{equation}
w_{,t}+v_iw_{,i}=s_{ij}d_{ij}=\tau\gammadot .
\label{eq:work_balance}
\end{equation}

\added{For the heat flux in Eq.~\eqref{eq:energy},} rather than restricting ourselves to ordinary Fourier conduction,
we assume a generalized Fourier law derived from a convex heat-conduction potential~$E$
such that
\begin{equation}
 h_i=-\frac{\partial E}{\partial g_i},
 \quad g_i=T_{,i}, \quad g=|\bg| ,
\label{eq:heat_potential}
\end{equation}
a choice that will let us examine, later on, how the nonlinearity of conduction itself affects the near-source exponents.

\subsection{\added{Power-law constitutive model}}
\label{subsec:power_laws}

To make the ensuing analysis tractable, we take all the constitutive functions introduced above to be power laws:
\begin{subequations}
\begin{align}
 \bar{c} &= \bar{c}_0\left(\frac{T}{T_0}\right)^{q},\label{eq:heat_capacity_power}\\
 \Delta &= \frac{\sigma_0\gammadot_0}{m+1}
 \left(\frac{\gammadot}{\gammadot_0}\right)^{m+1}
 \left(\frac{w}{w_0}\right)^{\nbar}
 \left(\frac{T}{T_0}\right)^l,\label{eq:plastic_potential_power}\\
 E &= \frac{h_0 g_0}{k+1}
 \left(\frac{T}{T_0}\right)^{p}
 \left(\frac{g}{g_0}\right)^{k+1},\label{eq:conduction_potential_power}
\end{align}
\end{subequations}
with
\begin{equation}
 \nbar=\frac{n}{n+1} .
\label{eq:nbar}
\end{equation}
Equivalently,
\begin{equation}
 \bar{c}=C T^{q},\quad
 \Delta=\frac{A}{m+1}\gammadot^{m+1}T^l w^{\nbar},\quad
 E=\frac{B}{k+1}g^{k+1}T^{p} .
\label{eq:reduced_powers}
\end{equation}
where
\begin{equation}
 C=\bar{c}_0T_0^{-q},\quad
 A=\sigma_0\gammadot_0^{-m}w_0^{-\nbar}T_0^{-l},\quad
 B=h_0T_0^{-p}g_0^{-k} .
\end{equation}
The corresponding deviatoric flow law and heating rate are
\begin{equation}
 s_{ij}=2A T^l w^{\nbar}\gammadot^{m-1}d_{ij},
 \quad
 s_{ij}d_{ij}=A T^l w^{\nbar}\gammadot^{m+1} .
\label{eq:flow_law_explicit}
\end{equation}
It is worth noting that $B$ reduces to the ordinary thermal conductivity precisely when $k=1$ and $p=0$; for general $p$ and $k$, the apparent conductivity, defined as the ratio of flux to gradient, is instead $B T^{p} g^{k-1}$, and it is this generalized dependence that will later produce the power-law temperature singularities of Sections~\ref{sec:3d} and~\ref{sec:2d}.

\begin{table*}[t]
\centering
\caption{Representative material constants used in the scaling examples, adapted from the material table and source references in Gioia and Ortiz~\cite{GioiaOrtiz1996}. The values are illustrative: their reference strain rates, of order $10^5\,$s$^{-1}$, and reference temperature, $T_0=295\,$K, are those of the dynamic problems for which they were fitted, and their extrapolation to the near-melting temperatures of additive manufacturing is uncertain. They should be refit for the actual alloy, temperature interval and process window of interest. The reference plastic work is $w_0=\sigma_0\gamma_0$; for the $k=1$ examples $K_0=h_0/g_0$ is the reference thermal conductivity. The shear modulus $G$ and the thermal expansion coefficient $\alpha$ are standard room-temperature values, not taken from~\cite{GioiaOrtiz1996}; $G$ enters only the elastic-viscoplastic model of Section~\ref{sec:residual_march} and Appendix~\ref{app:elastic}.}
\label{tab:material_constants}
\begin{tabular}{lccc}
\toprule
Constant & Pure Al & Iron & OFHC Cu \\
\midrule
$\sigma_0$ (MPa) & 125 & 420 & 265 \\
$T_0$ (K) & 295 & 295 & 295 \\
$\gamma_0$ & 0.05 & 0.15 & 0.20 \\
$\gammadot_0$ (s$^{-1}$) & $1.53\times10^5$ & $4.0\times10^5$ & $5.0\times10^5$ \\
$m$ & 0.254 & 0.200 & 0.200 \\
$n$ & 0.040 & 0.085 & 0 \\
$l$ & -0.400 & -0.600 & -0.300 \\
$\bar{c}_0$ (J kg$^{-1}$ K$^{-1}$) & 888 & 446 & 381 \\
$q$ & 0.252 & 0.449 & 0.147 \\
$K_0$ (W m$^{-1}$ K$^{-1}$) & 163 & 55.4 & 387 \\
$p$ & 0.437 & -0.405 & -0.081 \\
$\rho$ (kg m$^{-3}$) & 2700 & 7800 & 8950 \\
$\beta$ & 0.95 & 0.95 & 0.95 \\
$G$ (GPa) & 26 & 82 & 48 \\
$\alpha$ ($10^{-6}\,$K$^{-1}$) & 23.1 & 11.8 & 16.5 \\
\bottomrule
\end{tabular}
\end{table*}

\subsection{\added{Summary of the governing equations}}
\label{subsec:summary_governing}

\added{For later reference, we collect next the complete set of governing equations, written in the
Eulerian frame that moves with the source. The balance of linear momentum and the balance of energy
read
\begin{equation*}
 \rho\,\Dt v_i=s_{ij,j}+P_{,i},
 \qquad
 \rho\,\bar c\,\Dt T=-h_{i,i}+\beta\,s_{ij}d_{ij},
\end{equation*}
and they are complemented by the kinematic constraint, which replaces the balance of mass, and by
the evolution of the plastic work,
\begin{equation*}
 v_{i,i}=\alpha\,\Dt T,
 \qquad
 \Dt w=s_{ij}d_{ij} .
\end{equation*}
The constitutive equations of the material are
\begin{equation*}
 s_{ij}=\frac{\partial\Delta}{\partial d_{ij}}(\bd,T,w),
 \qquad
 h_i=-\frac{\partial E}{\partial g_i}(\bg,T),
 \qquad
 \bar c=\bar c(T),
\end{equation*}
with the power-law forms of Eqs.~\eqref{eq:heat_capacity_power}--\eqref{eq:conduction_potential_power},
and the material data of Table~\ref{tab:material_constants}. The unknowns of the problem are the
velocity $\bv$, the pressure $P$, the temperature $T$ and the plastic work $w$. On the free surface
$x_1=0$, the body is traction free and thermally insulated,
\begin{equation*}
 \sigma_{i1}=0,
 \qquad
 h_1=0,
\end{equation*}
except at the heat source. The heat losses to the surrounding gas, neglected in the second
condition, are discussed in Section~\ref{sec:3d}.}

With these data, the description of the thermomechanical problem is closed: the geometry, the
balance equations and the material response have all been specified. What remains, before any
specific solution can be obtained, is to prescribe the heat source itself, that is, the boundary condition that completes the initial boundary-value problem and, ultimately, selects the particular similarity field that develops near it. Two such scenarios lend themselves to closed-form treatment, and we study them in turn in Sections~\ref{sec:3d} and~\ref{sec:2d}.
\added{We note that the model describes the solid only. The melt pool, and with it the latent heat
of fusion, belongs to the inner region that regularizes the similarity fields near the source, and
we show in Section~\ref{sec:3d} that the latent heat does not modify the leading outer fields.}

\section{Three-dimensional moving point-source solution}%
\label{sec:3d}

\begin{figure}[t]
\centering
\includegraphics[width=0.92\textwidth]{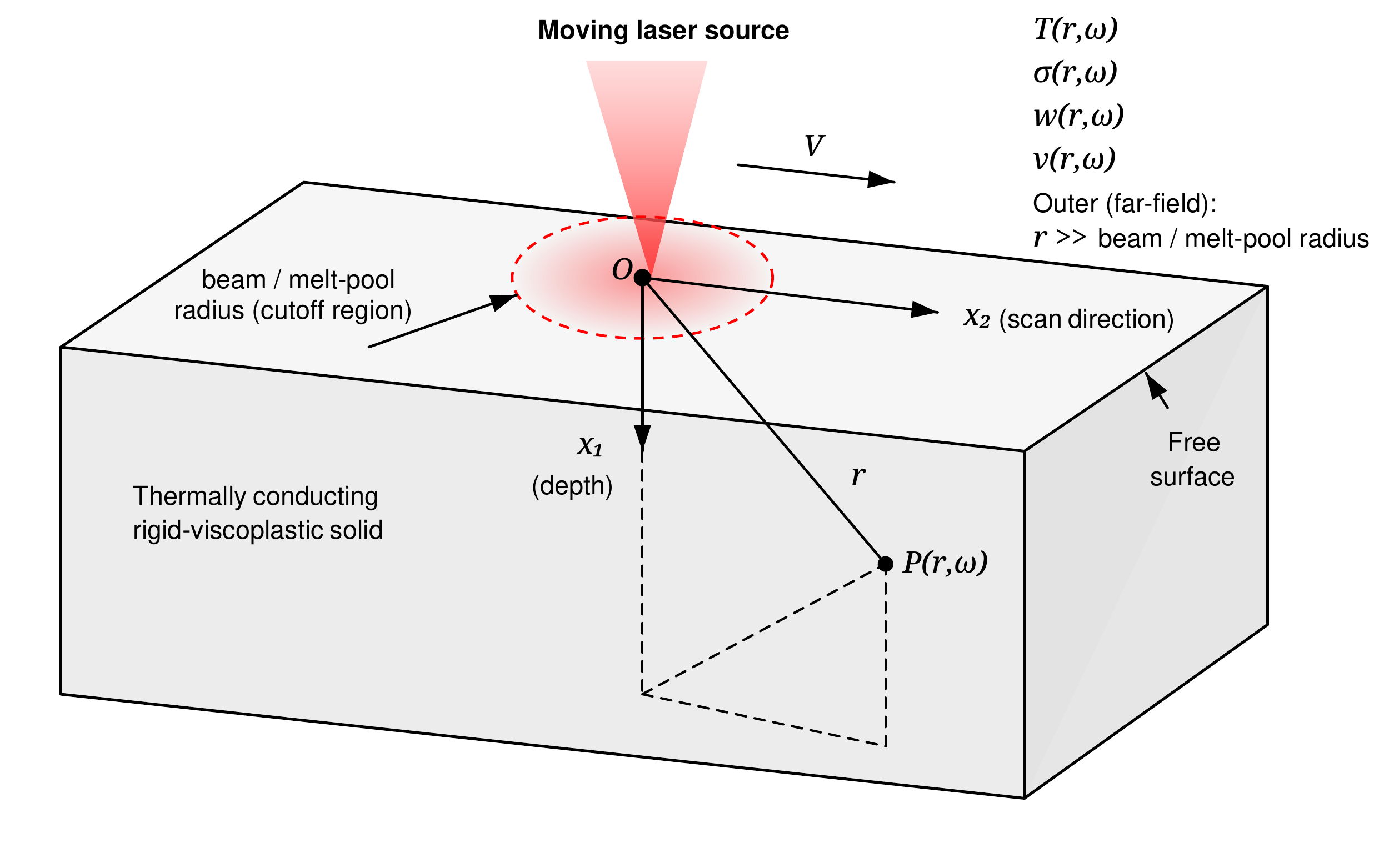}
\caption{Three-dimensional mathematical idealization of the moving point-source problem. The laser is modeled as a localized moving source on the free surface of a conducting half-space. The local frame translates with the source; $x_2$ is the scan direction, $x_3$ is transverse to the scan direction, and $x_1$ measures depth. The outer asymptotic fields are described in terms of the radial distance $r$, the polar angle $\theta$ from the depth axis and the azimuthal angle $\varphi$ in the free-surface plane, with conducting solid angle $\Omega_3=2\pi$; the beam or melt-pool radius provides the inner cutoff for the singular fields.}%
\label{fig:geometry}
\end{figure}

We consider first the geometrically simplest, and physically most representative, situation: a laser source localized near the free surface of a half-space and moving at constant speed~$V$ in the scan direction~$x_2$. The geometry and notation are collected in Fig.~\ref{fig:geometry}. Working in a local frame centered at the beam and moving with it, the material derivative may be approximated by
\begin{equation}
 \Dt(\cdot)\simeq -V\frac{\partial(\cdot)}{\partial x_2},
\label{eq:moving_derivative}
\end{equation}
an approximation that amounts to neglecting the material velocity induced by thermal expansion and plastic accommodation, which is much smaller than the scan speed $V$ itself. Close to the source, we further neglect inertia, as is standard in this quasi-static regime, and plastic heat generation in the leading temperature field, since the latter is dominated by conduction. With these simplifications, the governing equations\added{ of Section~\ref{subsec:summary_governing}} reduce to
\begin{subequations}
\begin{align}
 \nabla\cdot(\bs+P\bvec I)&=\bvec 0,\label{eq:quasistatic_3d}\\
 \nabla\cdot\bvec h&=0,\label{eq:conduction_3d}\\
 -Vw_{,2}&=s_{ij}d_{ij},\label{eq:work_3d}\\
 \nabla\cdot\bv&=-\alpha V T_{,2} .\label{eq:thermal_expansion_3d}
\end{align}
\end{subequations}

Let $r$ denote the distance from the source and let $\Omega_3$ be the solid angle into which heat is
conducted (for a full space $\Omega_3=4\pi$, while for a surface source radiating into an insulated
half-space, as in the process idealization of Fig.~\ref{fig:geometry}, the angle is halved and $\Omega_3=2\pi$). A simple energy balance on a hemisphere of radius~$r$ then shows that the radial heat flux~$h_r$ satisfies
\begin{equation}
 \Omega_3 r^2 h_r=Q,
 \quad
 h_r=B T^{p}\left(-\frac{\partial T}{\partial r}\right)^k,
\label{eq:3d_flux_balance}
\end{equation}
where $Q$ is the absorbed laser power. For $k+p\ne0$ and $k\ne2$, the power-law solution is
\begin{equation}
 T(r)\sim C_3 r^b,\quad
 b=\frac{k-2}{k+p},\quad
 C_3=\left(\frac{Q}{\Omega_3 B(-b)^k}\right)^{1/(k+p)} .
\label{eq:3d_temperature}
\end{equation}
Ordinary Fourier conduction is recovered, as a special case, in the familiar $T\sim Q/(\Omega_3 K r)$ singularity. It is worth pointing out that a point-source field with bounded temperature would require $b>0$, that is, $k>2$ when $k+p>0$; such superquadratic heat conduction is not expected in ordinary metals, and we do not pursue it further here. The point-source model should therefore be understood, throughout, as the outer limit of a solution regularized at small scale by a finite beam radius or melt-pool radius.

\added{Two physical effects that are absent from the energy balance~\eqref{eq:3d_flux_balance}
deserve a comment. The first one is the latent heat of fusion, which is crucial, both physically and
numerically, in simulations that resolve the melt pool, since the enthalpy jumps across the
solid--liquid interface. Here, however, the melt pool lies within the inner region that regularizes
the point-source solution, and the interface is not part of the problem. Moreover, in the frame
that moves with the source and in the steady state, every particle that crosses the melting front
ahead of the source crosses the solidification front behind it, so that the latent heat absorbed at
the former is released, exactly, at the latter. Hence, the latent heat cancels in the energy balance
on any hemisphere that encloses the melt pool, and Eq.~\eqref{eq:3d_flux_balance} is unchanged.
Seen from distances large compared with the size of the melt pool, the latent heat acts as a pair
of sources of equal and opposite strength ---a sink ahead of the source and a source behind it---,
that is, as a thermal dipole, whose temperature perturbation decays as $r^{-2}$, one power of $r$
faster than the leading field (as $r^{-1}$ for the line source of Section~\ref{sec:2d}, compared
with the logarithm of the leading field). For Fourier conduction, its size relative to the leading
field is of order $(\rho LVA_m/Q)(\ell_m/r)$, where $L$ is the latent heat of fusion, and $A_m$ and
$\ell_m$ are the area of the cross section and the length of the melt pool. The first factor is the
fraction of the absorbed power that is spent in melting. With $L=397$, $247$ and $205\,$kJ/kg for
Pure Al, Iron and OFHC Cu, the melt-pool radii of Section~\ref{sec:rosenthal} and the processes of
Table~\ref{tab:residual_scales}, it lies between $0.4$ and $3\%$ for directed-energy deposition, and
between $2$ and $15\%$ for laser powder-bed fusion, whereas the second factor is smaller than one
outside the melt pool. Consequently, the latent heat of fusion modifies neither the exponents nor
the angular functions obtained below.}

\added{The second effect is the heat lost by the free surface to the surrounding gas, by natural
and forced convection ---including the convection driven by the large temperature gradients near
the source--- and by radiation. These losses can be described by a heat transfer coefficient $h$,
such that the heat flux leaving the free surface is $h(T-T_{\mathrm{amb}})$. Radiation can be
written in this form without linearization, since $\epsilon\sigma_{\mathrm{SB}}(T^4-T_{\mathrm{amb}}^4)
=h_{\mathrm{rad}}(T)(T-T_{\mathrm{amb}})$, with
$h_{\mathrm{rad}}(T)=\epsilon\sigma_{\mathrm{SB}}(T^2+T_{\mathrm{amb}}^2)(T+T_{\mathrm{amb}})$,
where $\epsilon$ is the emissivity and $\sigma_{\mathrm{SB}}$ the Stefan--Boltzmann constant. This
coefficient increases with the temperature and, in the solid, where the temperature is below the
melting one, it does not exceed $67$, $402$ and $181\,$W/(m$^2$K) for Pure Al, Iron and OFHC Cu,
respectively, even for a black body ($\epsilon=1$). A value $h=10^3\,$W/(m$^2$K) is thus a
conservative upper bound for the combined effect of radiation and convection. For Fourier
conduction, $T-T_{\mathrm{amb}}=Q/(2\pi Kr)$ near the source, and the heat lost through the free
surface within a distance $r$ of the source is at most
\begin{equation*}
 \int_0^r h\,\frac{Q}{2\pi K r'}\,2\pi r'\,\dd r'=Q\,\frac{hr}{K} .
\end{equation*}
Relative to the absorbed power, the losses are thus of order $hr/K$, and, as the advective term of
the energy balance, they vanish as $r\to0$. They do not modify the leading fields, and only
introduce an outer length, $K/h$, beyond which they become significant. With $h=10^3\,$W/(m$^2$K), a
conservative estimate, this length is $163$, $55$ and $387\,$mm for Pure Al, Iron and OFHC Cu,
respectively, much larger than the advective length that limits the validity of the near-source
fields (Section~\ref{sec:rosenthal}) and than the radius $r_{\mathrm{amb}}$ of the process zone of
Table~\ref{tab:residual_scales}, where the losses amount to at most $10\%$ of the absorbed power
(Iron, DED). The insulated free surface is therefore an appropriate idealization for the near-source
fields.}

The central \emph{ansatz} of the asymptotic solution, and the one from which everything else in this
section follows, is that the thermomechanical fields separate into a radial power and a purely
angular function, as in
\begin{equation}
\begin{aligned}
 v_i&=r^a\widehat v_i(\omega), &
 T&=r^b\widehat T(\omega), &
 w&=r^c\widehat w(\omega), &
 s_{ij}&=r^d\widehat s_{ij}(\omega), &
 P&=r^e\widehat P(\omega). &&
\end{aligned}
\label{eq:3d_ansatz}
\end{equation}
In these equations, $\omega$ denotes the angular position on the conducting solid angle and $a,b,c,d,e$ are exponents still to be determined. Substituting this assumption into Eqs.~\eqref{eq:quasistatic_3d}-\eqref{eq:thermal_expansion_3d} and~\eqref{eq:flow_law_explicit}, and balancing the powers of $r$ that appear on either side of each equation, gives the algebraic relations
\begin{subequations}
\begin{align}
 d-1&=e-1,\label{eq:balance_momentum}\\
 d&=(a-1)m+c\nbar+bl,\label{eq:balance_flow}\\
 c-1&=(a-1)(m+1)+c\nbar+bl,\label{eq:balance_work}\\
 a-1&=b-1 .\label{eq:balance_kinematics}
\end{align}
\end{subequations}
Therefore,
\begin{equation}
 a=b,
 \quad
 c=\frac{b(m+1+l)-m}{1-\nbar},
 \quad
 d=e=c-b .
\label{eq:3d_exponents}
\end{equation}
Together, Eqs.~\eqref{eq:3d_temperature} and~\eqref{eq:3d_exponents} complete the three-dimensional similarity solution at the level of scaling exponents and of the amplitudes set by the heat source; what remains is to determine the angular functions themselves.

For the fully three-dimensional angular problem, it is natural to use spherical coordinates
$\omega\equiv(\theta,\varphi)$, whose polar axis we take to be the depth direction $x_1$ and whose azimuthal angle~$\varphi$ is measured, within the free-surface plane, from the scan direction $x_2$ toward $x_3$. Explicitly,
\begin{equation}
 x_1=r\cos\theta,\quad
 x_2=r\sin\theta\cos\varphi,\quad
 x_3=r\sin\theta\sin\varphi,
 \quad 0\le\theta\le\frac{\pi}{2} ,
\label{eq:3d_spherical_coordinates}
\end{equation}
so that the free surface corresponds to $\theta=\pi/2$. With this convention, a direct application
of the chain rule shows that the scan-direction derivative of a homogeneous angular field $r^\lambda
F(\theta,\varphi)$ can be written as
\begin{equation}
 \frac{\partial}{\partial x_2}\left(r^\lambda F\right)
 =r^{\lambda-1}\mathcal L_\lambda F,
\label{eq:x2_derivative_3d}
\end{equation}
where we have introduced the notation
\begin{equation}
 \mathcal L_\lambda F
 =\lambda F\sin\theta\cos\varphi
 +F_{,\theta}\cos\theta\cos\varphi
 -\frac{F_{,\varphi}}{\sin\theta}\sin\varphi .
\label{eq:angular_scan_operator_3d}
\end{equation}
For the point-source half-space heat problem, the leading thermal amplitude turns out to be
independent of the angle, hence $\widehat T=C_3$. We normalize it to $\widehat T=1$, and restore the
amplitude $C_3$ in Section~\ref{subsec:numerical_angular_solution_3d}. The moving-source derivative, however, still introduces the factor $\sin\theta\cos\varphi$ through Eq.~\eqref{eq:angular_scan_operator_3d}. It is this factor, and not the temperature amplitude, that carries the directional signature of the scan; it is also, we should stress, precisely the term that would be lost, and the physics with it, in a simplified axisymmetric meridional reduction of the problem.

We record next the angular velocity-gradient components, with hatted quantities understood to depend on $(\theta,\varphi)$ and with components taken in the orthonormal spherical basis $(\bvec e_r,\bvec e_\theta,\bvec e_\varphi)$:
\begin{subequations}
\begin{align}
 \widehat D_{rr}&=a\widehat v_r,\label{eq:3d_Drr_full}\\
 \widehat D_{\theta\theta}&=\widehat v_r+\widehat v_{\theta,\theta},\label{eq:3d_Dtt_full}\\
 \widehat D_{\varphi\varphi}&=\widehat v_r+\widehat v_\theta\cot\theta
 +\frac{1}{\sin\theta}\widehat v_{\varphi,\varphi},\label{eq:3d_Dpp_full}\\
 \widehat D_{r\theta}&=\frac{1}{2}\left(\widehat v_{r,\theta}+(a-1)\widehat v_\theta\right),\label{eq:3d_Drt_full}\\
 \widehat D_{r\varphi}&=\frac{1}{2}\left(\frac{1}{\sin\theta}\widehat v_{r,\varphi}+(a-1)\widehat v_\varphi\right),\label{eq:3d_Drp_full}\\
 \widehat D_{\theta\varphi}&=\frac{1}{2}\left(\widehat v_{\varphi,\theta}
 -\widehat v_\varphi\cot\theta+\frac{1}{\sin\theta}\widehat v_{\theta,\varphi}\right).\label{eq:3d_Dtp_full}
\end{align}
\end{subequations}
The trace of the velocity gradient follows directly as
\begin{equation}
 \widehat D_{kk}=(a+2)\widehat v_r+\widehat v_{\theta,\theta}
 +\widehat v_\theta\cot\theta+\frac{1}{\sin\theta}\widehat v_{\varphi,\varphi} .
\label{eq:3d_Dkk_full}
\end{equation}
Combining this with the thermal-dilatation relation~\eqref{eq:thermal_dilatation}, the thermal-expansion equation becomes
\begin{equation}
 \widehat D_{kk}=-\alpha V\,\mathcal L_b\widehat T,
\label{eq:3d_angular_kinematic_full}
\end{equation}
which, for the point-source benchmark, where $\widehat T=1$, simplifies to
\begin{equation}
 \widehat D_{kk}=-\alpha V\,b\sin\theta\cos\varphi .
\label{eq:3d_angular_kinematic_point}
\end{equation}
As usual, the deviatoric rates follow by subtracting the spherical part,
\begin{equation}
 \widehat d_{ij}=\widehat D_{ij}-\frac{1}{3}\widehat D_{kk}\delta_{ij},
 \quad i,j\in\{r,\theta,\varphi\} .
\label{eq:3d_dev_full}
\end{equation}
Substituting the assumption~\eqref{eq:3d_ansatz} into the balance of linear momentum~\eqref{eq:quasistatic_3d} yields three independent equations governing the angular dependence of the stress and pressure, namely,
\begin{subequations}
\begin{align}
 &(d+2)\widehat s_{rr}+\widehat s_{r\theta,\theta}+\cot\theta\,\widehat s_{r\theta}
 +\frac{1}{\sin\theta}\widehat s_{r\varphi,\varphi}
 -\widehat s_{\theta\theta}-\widehat s_{\varphi\varphi}+e\widehat P=0,\label{eq:3d_mom_r_full}\\
 &(d+2)\widehat s_{r\theta}+\widehat s_{\theta\theta,\theta}
 +\cot\theta\,\widehat s_{\theta\theta}
 +\frac{1}{\sin\theta}\widehat s_{\theta\varphi,\varphi}
 +\widehat s_{r\theta}-\cot\theta\,\widehat s_{\varphi\varphi}
 +\widehat P_{,\theta}=0,\label{eq:3d_mom_t_full}\\
 &(d+2)\widehat s_{r\varphi}+\widehat s_{\theta\varphi,\theta}
 +2\cot\theta\,\widehat s_{\theta\varphi}
 +\frac{1}{\sin\theta}\widehat s_{\varphi\varphi,\varphi}
 +\widehat s_{r\varphi}+\frac{1}{\sin\theta}\widehat P_{,\varphi}=0 .
\label{eq:3d_mom_p_full}
\end{align}
\end{subequations}
In the same way, the plastic-work equation~\eqref{eq:work_3d} simplifies to
\begin{equation}
 -V\mathcal L_c\widehat w=\widehat s_{rr}\widehat d_{rr}
 +\widehat s_{\theta\theta}\widehat d_{\theta\theta}
 +\widehat s_{\varphi\varphi}\widehat d_{\varphi\varphi}
 +2\left(\widehat s_{r\theta}\widehat d_{r\theta}
 +\widehat s_{r\varphi}\widehat d_{r\varphi}
 +\widehat s_{\theta\varphi}\widehat d_{\theta\varphi}\right),
\label{eq:3d_work_full}
\end{equation}
while the angular constitutive equations, obtained by inserting the ansatz into Eq.~\eqref{eq:flow_law_explicit}, read
\begin{subequations}
\begin{align}
 \widehat s_{ij}&=2A\widehat T^l\widehat w^{\nbar}
 \widehat\gammadot^{m-1}\widehat d_{ij},
 \quad i,j\in\{r,\theta,\varphi\},\label{eq:3d_constitutive_full}\\
 \widehat\gammadot&=\left[2\left(\widehat d_{rr}^2+\widehat d_{\theta\theta}^2
 +\widehat d_{\varphi\varphi}^2
 +2\widehat d_{r\theta}^2+2\widehat d_{r\varphi}^2
 +2\widehat d_{\theta\varphi}^2\right)\right]^{1/2},\label{eq:3d_gammadot_full}\\
 0&=
 \widehat s_{rr}+\widehat s_{\theta\theta}+\widehat s_{\varphi\varphi} .
\label{eq:3d_stress_trace_full}
\end{align}
\end{subequations}
The free surface must be traction free, and this requires at $\theta=\pi/2$ that
\begin{equation}
 \widehat s_{r\theta}=0,\quad
 \widehat s_{\theta\varphi}=0,\quad
 \widehat s_{\theta\theta}+\widehat P=0 .
\label{eq:3d_free_surface_bc}
\end{equation}
No further conditions are needed. Since $a=b\neq0$, rigid translations and rotations, which are homogeneous of degrees $0$ and $1$, are not of the form~\eqref{eq:3d_ansatz}, and the amplitude of the solution is fixed by the thermal-expansion forcing in Eq.~\eqref{eq:3d_angular_kinematic_point}.

\begin{table*}[t]
\centering
\caption{Heat-source dimensionality and leading thermal behavior. Here $Q_D$ is total absorbed power for $D=3$ and absorbed line power for $D=2$; $\Omega_D$ is the conducting solid angle or angle.}%
\label{tab:heat_dimensions}%
\small
\begin{tabular}{@{}llll@{}}
\toprule
Case & $D$ & Flux balance & Leading temperature \\
\midrule
Point source & 3 & $\Omega_3 r^2 h_r=Q_3$ & $T\sim C_3r^{(k-2)/(k+p)}$ \\
Line source & 2 & $\Omega_2 r h_r=Q_2$ & $T\sim C_2r^{(k-1)/(k+p)}$ \\
2D Fourier & 2 & $\Omega_2 rK(-T_r)=Q_2$ & $T\sim T_*+\frac{Q_2}{\Omega_2K}\log\frac{R}{r}$ \\
\bottomrule
\end{tabular}
\end{table*}

\begin{table*}[t]
\centering
\caption{Representative similarity exponents for $k=1$ using the material data in Table~\ref{tab:material_constants}. The three-dimensional values use $b=-1/(1+p)$; the two-dimensional line-source values have $b=0$ with logarithmic thermal factors. Negative exponents are singular as $r\to0$ and decay away from the source.}%
\label{tab:exponents}
\small
\begin{tabular}{@{}llrrrl@{}}
\toprule
Material & Geometry & $b=a$ & $c$ & $d=e$ & Comment \\
\midrule
Pure Al & 3D point & -0.696 & -0.882 & -0.186 & weak \\
Iron & 3D point & -1.681 & -1.311 & 0.370 & regularized \\
OFHC Cu & 3D point & -1.088 & -1.179 & -0.091 & very weak \\
Pure Al & 2D line & 0 & -0.264 & -0.264 & log $T$ \\
Iron & 2D line & 0 & -0.217 & -0.217 & log $T$ \\
OFHC Cu & 2D line & 0 & -0.200 & -0.200 & log $T$ \\
\bottomrule
\end{tabular}
\end{table*}

The numerical values collected in Table~\ref{tab:exponents} already illustrate the principal
qualitative result of this analysis: for the iron parameter set, thermal softening is strong enough
to turn the stress exponent positive in the three-dimensional point-source model, that is, to
regularize a field that would otherwise be singular at the source. Given the provenance of the
constants in Table~\ref{tab:material_constants}, this should be read as an illustration of the
mechanism, which requires $b(m+1+l)-m>b(1-\nbar)$, rather than as a prediction for a particular
steel.

\subsection{Numerical solution of the fully three-dimensional problem}%
\label{subsec:numerical_angular_solution_3d}

Equations~\eqref{eq:3d_angular_kinematic_full}-\eqref{eq:3d_free_surface_bc} define a nonlinear boundary-value problem on the hemisphere. Before discretizing it, it pays to examine the plastic-work equation~\eqref{eq:3d_work_full}, since it dictates the structure of the solution behind the source. This is a transport equation whose characteristics are the great circles joining the two points of the hemisphere where the unit vector $\bn=\bvec x/r$ is parallel to $\pm\bvec e_2$: the leading point $\mathcal P_+$, at $(\theta,\varphi)=(\pi/2,0)$, and the trailing point $\mathcal P_-$, at $(\theta,\varphi)=(\pi/2,\pi)$. The latter lies on the free surface, directly behind the source and, since the angular functions do not depend on $r$, it represents the whole wake line $x_1=x_3=0$, $x_2<0$. The analysis is simplest in spherical coordinates whose polar axis is the scan direction,
\begin{equation}
 \bn=\left(\sin\psi\cos\vartheta,\ \cos\psi,\ \sin\psi\sin\vartheta\right),
 \quad 0\le\psi\le\pi,\quad -\frac{\pi}{2}\le\vartheta\le\frac{\pi}{2},
\label{eq:3d_scan_axis_coordinates}
\end{equation}
where the components refer to the axes $(x_1,x_2,x_3)$. In these coordinates, $\mathcal P_+$ and $\mathcal P_-$ are the poles $\psi=0$ and $\psi=\pi$, the characteristics are the meridians $\vartheta=\mathrm{const}$, and the free surface consists of the two meridians $\vartheta=\pm\pi/2$. Along each meridian, Eq.~\eqref{eq:3d_work_full} reduces to the linear ordinary differential equation
\begin{equation}
 V\left(\sin\psi\,\widehat w_{,\psi}+|c|\cos\psi\,\widehat w\right)=\mathcal D,
 \qquad \mathcal D=\widehat s_{ij}\widehat d_{ij}\ge0,
\end{equation}
whose only solution that is bounded at $\mathcal P_+$ is
\begin{equation}
 \widehat w(\psi,\vartheta)=\frac{1}{V\sin^{|c|}\psi}
 \int_0^\psi\sin^{|c|-1}\psi'\,\mathcal D(\psi',\vartheta)\,\dd\psi' .
\label{eq:3d_work_characteristic}
\end{equation}
Two conclusions follow from Eq.~\eqref{eq:3d_work_characteristic}. First, $\widehat w$ is regular at the leading point, where $\widehat w=\mathcal D/(|c|V)$, and diverges at the trailing point as
\begin{equation}
 \widehat w\simeq \bar{K}(\vartheta)\cos^{-|c|}(\psi/2),\qquad \psi\to\pi ,
\label{eq:3d_wake_singularity}
\end{equation}
with an amplitude $\bar{K}(\vartheta)$ proportional to the total dissipation accumulated along the characteristic that reaches $\mathcal P_-$ from the direction $\vartheta$. In physical terms, material particles that pass near the source at different depths and lateral offsets accumulate different amounts of plastic work, and they carry it unchanged along the wake. Second, since $\bar{K}$ depends on $\vartheta$, the limit of $\widehat w\cos^{|c|}(\psi/2)$ at $\mathcal P_-$ depends on the direction of approach, and no representation of $\widehat w$ as a fixed singular envelope times a function that is smooth at $\mathcal P_-$ can capture it. The constitutive law~\eqref{eq:3d_constitutive_full} transfers this structure to the stress and pressure fields, which diverge at $\mathcal P_-$ as $\cos^{-\kappa}(\psi/2)$, with $\kappa=|c|\nbar$, and with direction-dependent amplitudes as well.

Guided by this analysis, we write
\begin{equation}
 \widehat w=\cos^{-|c|}(\psi/2)\,\exp\eta,
 \qquad
 \widehat s_{ij}=\cos^{-\kappa}(\psi/2)\,\widetilde s_{ij},
 \qquad
 \widehat P=\cos^{-\kappa}(\psi/2)\,\widetilde P,
\label{eq:3d_envelopes}
\end{equation}
and solve for the Cartesian components of the velocity, for $\eta$, for $\widetilde P$ and for five independent components of $\widetilde s_{ij}$, with $\widetilde s_{33}=-\widetilde s_{11}-\widetilde s_{22}$. Cartesian components avoid the singularity of the spherical basis at the poles and, by the symmetry of the problem about the scan plane $x_3=0$, $\widehat v_3$, $\widetilde s_{13}$ and $\widetilde s_{23}$ are odd functions of $\vartheta$ while the remaining fields are even. Each of these scalar fields, generically denoted $Y$, is expanded as
\begin{equation}
 Y(\psi,\vartheta)=\sum_{j=0}^{M}\sum_{\nu=0}^{N}Y_{\nu j}\,
 T_\nu\!\left(2\cos\tfrac{\psi}{2}-1\right)\sin^j\tfrac{\psi}{2}
 \begin{Bmatrix}\cos j\vartheta\\ \sin j\vartheta\end{Bmatrix},
\label{eq:3d_basis}
\end{equation}
where $T_\nu$ is the Chebyshev polynomial of degree $\nu$ and the cosine (sine) terms are used for the even (odd) fields. The factor $\sin^j(\psi/2)$ renders the expansion regular at $\mathcal P_+$, where every field must be smooth, whereas at $\mathcal P_-$ it tends to one, so that the expansion admits the direction-dependent limit required by Eq.~\eqref{eq:3d_wake_singularity}. The velocity must remain continuous at $\mathcal P_-$, since a direction-dependent limit would make the rate of deformation of order $\cos^{-1}(\psi/2)$ there, that is, singular along the whole wake line, where no source acts; its terms with $j\ge1$ carry, accordingly, an additional factor $\cos(\psi/2)$. Finally, the use of polynomials in $\cos(\psi/2)$, rather than in $\cos\psi$, allows both even and odd powers of the angular distance to $\mathcal P_-$.

The derivatives of the homogeneous fields follow from
\begin{equation}
 \frac{\partial}{\partial x_j}\left(r^\lambda F\right)=r^{\lambda-1}\left(\lambda F n_j+(\nabla_{\!S}F)_j\right),
 \qquad
 \nabla_{\!S}F=\bvec e_\psi F_{,\psi}+\frac{1}{\sin\psi}\bvec e_\vartheta F_{,\vartheta},
\end{equation}
where $\bvec e_\psi$ and $\bvec e_\vartheta$ are the unit vectors tangent to the coordinate lines. The kinematic constraint~\eqref{eq:3d_angular_kinematic_point}, the momentum balance~\eqref{eq:quasistatic_3d} written for the regular parts of Eq.~\eqref{eq:3d_envelopes}, the plastic-work equation~\eqref{eq:3d_work_full} written for $\eta$, and the flow law are collocated on a tensor grid of Chebyshev points in $\cos(\psi/2)$ and $\cos\vartheta$, while the traction-free conditions $\widetilde\sigma_{11}=\widetilde\sigma_{12}=\widetilde\sigma_{13}=0$ are imposed at collocation points distributed along the entire free surface, up to the trailing point. The flow law is imposed in its inverse form
\begin{equation}
 \widehat d_{ij}=\frac{1}{2}\left(A\,\widehat T^l e^{\nbar\eta}\right)^{-1/m}\widetilde\tau^{\,1/m-1}\,\widetilde s_{ij},
 \qquad
 \widetilde\tau=\left(\widetilde s_{ij}\widetilde s_{ij}/2\right)^{1/2},
\label{eq:3d_inverse_flow}
\end{equation}
which is equivalent to Eq.~\eqref{eq:3d_constitutive_full} but, unlike the latter, remains smooth where the strain rate is small. For $m\simeq0.2$ this is not a minor point, because the strain rate is small along the depth axis below the source. The resulting overdetermined system is solved by a Levenberg-Marquardt iteration with an exact Jacobian, proceeding by continuation in $(N,M)$, and, as in Section~\ref{sec:2d}, in dimensionless form with $V=\alpha=A=1$ and $\widehat T=1$. The dimensional fields follow from the power-law structure of the equations. With $T=C_3r^b$ and $\lambda=\alpha VC_3$, the velocity scales with $\lambda$, the plastic work with $W=\left(AC_3^l\lambda^{m+1}/V\right)^{1/(1-\nbar)}$, and the stress and pressure with $S=AC_3^l\lambda^m W^{\nbar}$; that is, $v_i=\lambda r^a\widehat v_i$, $w=Wr^c\widehat w$, $s_{ij}=Sr^d\widehat s_{ij}$ and $P=Sr^e\widehat P$, with the hatted functions computed in dimensionless form.

\begin{table*}[t]
\centering
\caption{Convergence of the three-dimensional angular solution under refinement of the Chebyshev degree $N$ and the number of azimuthal modes $M$ in Eq.~\eqref{eq:3d_basis}: RMS residual of the collocation system and maximum change, with respect to the preceding row, of the velocity, pressure and stress at six points of the hemisphere. Dimensionless units, $V=\alpha=A=1$, in which the stress is of order one.}%
\label{tab:3d_convergence}
\small
\begin{tabular}{@{}lcccccc@{}}
\toprule
 & \multicolumn{2}{c}{Pure Al} & \multicolumn{2}{c}{Iron} & \multicolumn{2}{c}{OFHC Cu}\\
\cmidrule(lr){2-3}\cmidrule(lr){4-5}\cmidrule(lr){6-7}
$(N,M)$ & RMS & change & RMS & change & RMS & change \\
\midrule
$(8,4)$ & $2.7\times10^{-3}$ & $1.0\times10^{-1}$ & $7.9\times10^{-3}$ & $1.2\times10^{-1}$ & $4.9\times10^{-3}$ & $1.5\times10^{-1}$ \\
$(10,5)$ & $1.3\times10^{-3}$ & $6.6\times10^{-2}$ & $4.1\times10^{-3}$ & $8.2\times10^{-2}$ & $2.2\times10^{-3}$ & $1.3\times10^{-1}$ \\
$(12,6)$ & $7.2\times10^{-4}$ & $5.8\times10^{-2}$ & $1.8\times10^{-3}$ & $1.1\times10^{-1}$ & $1.1\times10^{-3}$ & $1.1\times10^{-1}$ \\
$(16,8)$ & $2.6\times10^{-4}$ & $2.2\times10^{-2}$ & $5.9\times10^{-4}$ & $5.0\times10^{-2}$ & $3.9\times10^{-4}$ & $2.7\times10^{-2}$ \\
$(20,10)$ & $1.2\times10^{-4}$ & $7.4\times10^{-3}$ & $2.9\times10^{-4}$ & $2.0\times10^{-2}$ & $1.9\times10^{-4}$ & $1.4\times10^{-2}$ \\
$(28,10)$ & $6.8\times10^{-5}$ & $4.3\times10^{-3}$ & $2.1\times10^{-4}$ & $5.1\times10^{-3}$ & $8.8\times10^{-5}$ & $4.4\times10^{-3}$ \\
$(36,12)$ & $3.5\times10^{-5}$ & $2.2\times10^{-3}$ & $1.7\times10^{-4}$ & $4.9\times10^{-3}$ & $4.2\times10^{-5}$ & $1.6\times10^{-3}$ \\
\bottomrule
\end{tabular}
\end{table*}

Table~\ref{tab:3d_convergence} collects the results for the three materials of Table~\ref{tab:material_constants}. The RMS residual decreases steadily under refinement, and so does the change in the sampled fields between consecutive resolutions. At the finest resolution, $N=36$ and $M=12$, the RMS residual is $3.5\times10^{-5}$, $1.7\times10^{-4}$ and $4.2\times10^{-5}$ for Pure Al, Iron and OFHC Cu, respectively; for iron, the last refinement brings only a small improvement, because the traction residual near the trailing point stalls at about $9\times10^{-4}$. The convergence is algebraic rather than spectral, and the residual concentrates at two locations. The first is the depth axis below the source, where the strain rate is small and the rate-sensitive flow law, with $m\simeq0.2$, produces a thin layer across which the stress changes rapidly. The second, most visible for iron, is the trailing point itself, where the singular fields have the local structure described above. At the finest resolution, the solutions also satisfy, to discretization accuracy, relations that are implied by the angular equations but not imposed in the collocation. The resultant force on the hemisphere, which must vanish because $d\ne-2$, is below $10^{-6}$ of the integral of $|\widehat{\bsigma}|$; the plastic work agrees with the characteristic integral~\eqref{eq:3d_work_characteristic}, evaluated by adaptive quadrature, to within $7\times10^{-5}$; and, for OFHC Cu, whose mechanical problem does not depend on $\widehat w$ ($\nbar=0$) and is therefore antisymmetric under $x_2\to-x_2$, the pressure and $\widetilde s_{11}$ vanish on the plane $x_2=0$ to within $3\times10^{-4}$ of their maximum values. For Pure Al and Iron, which lack this symmetry, the same ratios are $1$--$2\times10^{-2}$.

\begin{figure}[ht]
\centering
\includegraphics[width=\columnwidth]{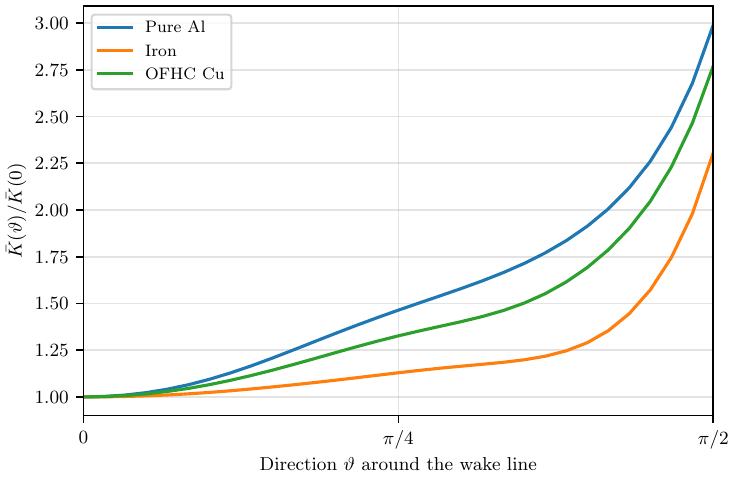}
\caption{Amplitude of the plastic-work singularity at the trailing point, $\bar{K}(\vartheta)=\lim_{\psi\to\pi}\widehat w\cos^{|c|}(\psi/2)$, as a function of the direction $\vartheta$ around the wake line ($\vartheta=0$: scan plane below the free surface; $\vartheta=\pi/2$: free surface), normalized with its value at $\vartheta=0$.}%
\label{fig:wake_amplitude}
\end{figure}

The direction dependence of the wake amplitude is precisely what makes the
representation~\eqref{eq:3d_basis} necessary. Figure~\ref{fig:wake_amplitude} shows $\bar
K(\vartheta)$, the limit of $\widehat w\cos^{|c|}(\psi/2)$ at $\mathcal P_-$, normalized with its
value on the scan plane: it grows monotonically from the scan plane to the free surface, by factors
of $3.0$, $2.3$ and $2.8$ for Pure Al, Iron and OFHC Cu. If, instead, $\exp\eta$ is forced to have a
unique limit at $\mathcal P_-$ (which is what a representation of $\eta$ that is smooth at the trailing point would impose) the residual decreases only marginally under refinement, from $7\times10^{-3}$-$9\times10^{-3}$ at $(N,M)=(12,6)$ to $6\times10^{-3}$--$7\times10^{-3}$ at $(20,10)$ for the three materials, with the plastic-work equation as its largest contributor, whereas the residual of the unrestricted solution decreases sixfold over the same range. The restricted solutions also fail the checks described above: the plastic work departs from the characteristic integral~\eqref{eq:3d_work_characteristic} by up to $8\times10^{-2}$.

The stress near the wake line has a particularly simple structure. As $\mathcal P_-$ is approached from any direction $\vartheta$, the normal stress $\widetilde\sigma_{11}$ and the three shear stresses vanish, to within $1.5\times10^{-2}$ of $\widetilde\sigma_{22}$, and the stress becomes a plane state of biaxial tension parallel to the free surface, with the longitudinal component $\widetilde\sigma_{22}$ larger than the transverse one: $\widetilde\sigma_{33}/\widetilde\sigma_{22}=0.32$--$0.33$, $0.41$--$0.45$ and $0.44$ for Pure Al, Iron and OFHC Cu, respectively, essentially independent of $\vartheta$, at the resolution $(36,12)$; they change by less than $5\%$ with respect to the resolution $(20,10)$. On the scan plane, the longitudinal stress is compressive ahead of the source and tensile behind it (Fig.~\ref{fig:3d_angular_stresses}). The line source of Section~\ref{subsec:angular_solution_2d} has the same sign pattern for the stress along the deposited track, but there the track is the line itself, $x_3$, which is perpendicular to the direction in which the line advances. The stress along the direction of motion, $\widehat\sigma_{22}$, vanishes identically for the line source, whereas it is the largest component for the point source.

\begin{figure}[ht]
\centering
\includegraphics[width=\columnwidth]{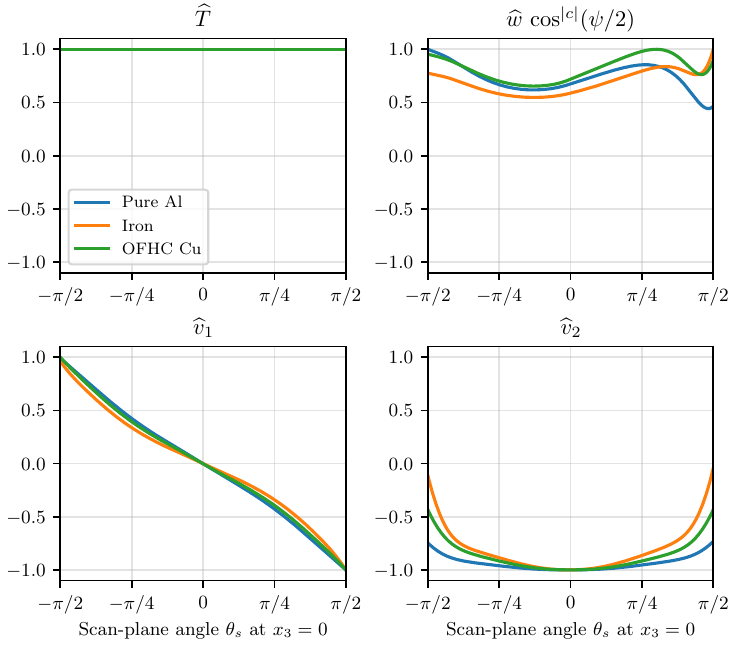}
\caption{Temperature, plastic work and velocity for the fully three-dimensional moving point-source problem on the scan plane $x_3=0$, as functions of the angle $\theta_s$ from the depth axis ($\theta_s<0$ behind the source). The panels show $\widehat T$, the regular part of the plastic work $\widehat w\cos^{|c|}(\psi/2)$, and the velocity components $\widehat v_1$ and $\widehat v_2$. Each component is normalized independently by its maximum absolute value, preserving sign. Material constants from Table~\ref{tab:material_constants}; resolution $N=20$, $M=10$.}%
\label{fig:3d_angular_kinematics}
\end{figure}

\begin{figure}[ht]
\centering
\includegraphics[width=\columnwidth]{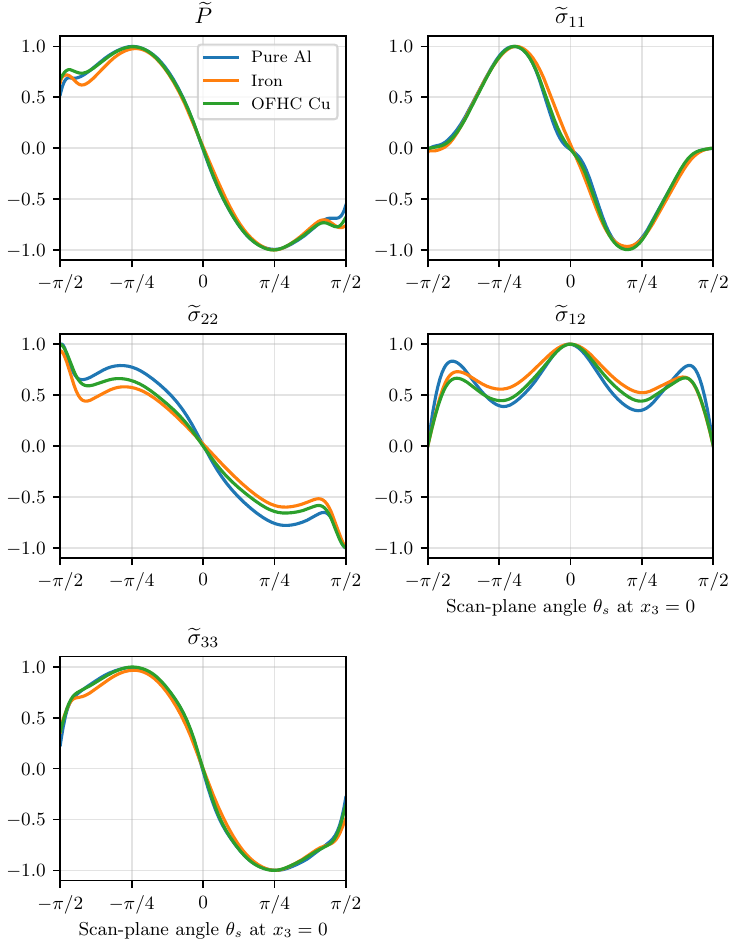}
\caption{Pressure and stress for the same problem and in the same format as Fig.~\ref{fig:3d_angular_kinematics}, shown through their regular parts $\widetilde P$, $\widetilde\sigma_{11}$, $\widetilde\sigma_{22}$, $\widetilde\sigma_{12}$ and $\widetilde\sigma_{33}$, that is, without the envelopes of Eq.~\eqref{eq:3d_envelopes}.}%
\label{fig:3d_angular_stresses}
\end{figure}

Figures~\ref{fig:3d_angular_kinematics} and~\ref{fig:3d_angular_stresses} show the angular functions on the scan plane $x_3=0$, plotted against the angle $\theta_s=\pi/2-\psi$ from the depth axis, so that $\theta_s<0$ behind the source and $\theta_s>0$ ahead of it. The first collects the temperature, the plastic work and the velocity, the second the pressure and the stress. The plastic work, the pressure and the stress are shown through their regular parts, that is, without the analytical envelopes of Eq.~\eqref{eq:3d_envelopes}.

\begin{figure}[ht]
\centering
\includegraphics[width=\columnwidth]{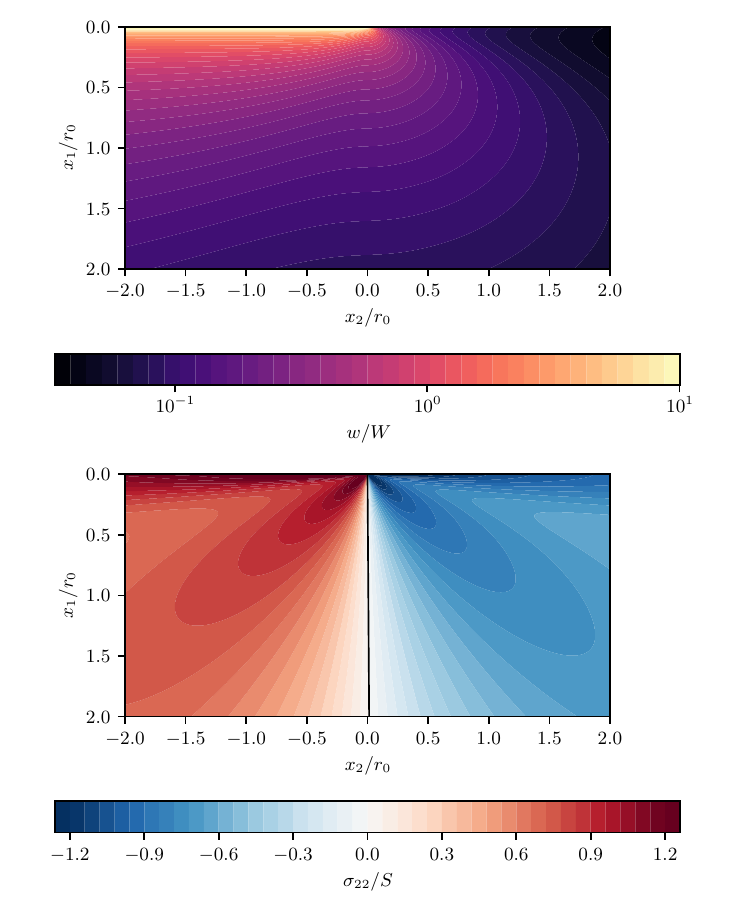}
\caption{Similarity fields of the three-dimensional point source on the scan plane $x_3=0$, with
the radial powers of Eq.~\eqref{eq:3d_ansatz} restored: plastic work $w/W$ (top, logarithmic
scale) and longitudinal stress $\sigma_{22}/S$ (bottom), the black line marking
$\sigma_{22}=0$. The source is at the origin, the scan direction is $x_2>0$ and $x_1$ is the
depth. The plastic work diverges along the wake line $x_1=0$, $x_2<0$. Pure Al, resolution $N=20$,
$M=10$; lengths in units of the reference length $r_0$.}%
\label{fig:3d_field_maps}
\end{figure}

Figures~\ref{fig:3d_angular_kinematics}--\ref{fig:wake_amplitude} display the solution on the
hemisphere. Restoring the radial powers of the ansatz~\eqref{eq:3d_ansatz} turns the angular
functions into fields on the scan plane, as in Fig.~\ref{fig:3d_field_maps}. Since the fields are
homogeneous, these maps are scale invariant: changing the size of the window rescales the
amplitudes, but leaves the pattern unchanged. Two features deserve notice. The plastic work, which
grows as $r^{c}$ toward the source, is concentrated behind it and diverges along the wake line, in
accordance with Eq.~\eqref{eq:3d_wake_singularity}. The longitudinal stress, for its part, changes
sign across the plane $x_2=0$: at a distance $r_0$ from the source, midway between the depth axis
and the free surface, $\sigma_{22}/S$ equals $-0.822$ ahead of the source and $+0.863$ behind it.

\section{Two-dimensional line-source and plane-strain limit}%
\label{sec:2d}

We turn next to the two-dimensional counterpart of Section~\ref{sec:3d}, which is motivated by a
different, but equally common, process idealization: a raster setup in which the laser sweeps
rapidly along $x_3$ at speed $V_3$ while the raster line itself advances much more slowly along
$x_2$ at speed $V_2$, with $V_3\gg V_2$. On time scales that are long compared with the fast raster
period, yet short compared with the slow $x_2$ advance, the absorbed power is effectively averaged
into a line source along $x_3$ that translates in the $x_2$ direction. It is this reduced, two-dimensional picture that we analyze in this section. The local cross-section is then the $(x_1,x_2)$ plane, and it is natural to introduce polar coordinates there,
\begin{equation}
 x_1=r\cos\theta,
 \quad
 x_2=r\sin\theta ,
\label{eq:polar_2d}
\end{equation}
so that
\begin{equation}
 \frac{\partial}{\partial x_2}
 =\sin\theta\frac{\partial}{\partial r}+\frac{\cos\theta}{r}\frac{\partial}{\partial\theta} .
\label{eq:x2_derivative_2d}
\end{equation}
In the moving frame, and in the same conduction-dominated, quasi-static limit adopted in Section~\ref{sec:3d}, the governing equations become
\begin{subequations}
\begin{align}
 &\frac{1}{r}\frac{\partial(rs_{rr})}{\partial r}
 +\frac{1}{r}\frac{\partial s_{\theta r}}{\partial\theta}
 -\frac{s_{\theta\theta}}{r}
 +\frac{\partial P}{\partial r}=0,
\label{eq:2d_mom_r}\\
 &\frac{1}{r}\frac{\partial(rs_{r\theta})}{\partial r}
 +\frac{1}{r}\frac{\partial s_{\theta\theta}}{\partial\theta}
 +\frac{s_{\theta r}}{r}
 +\frac{1}{r}\frac{\partial P}{\partial\theta}=0,
\label{eq:2d_mom_theta}\\
 &\frac{1}{r}\frac{\partial(rh_r)}{\partial r}
 +\frac{1}{r}\frac{\partial h_\theta}{\partial\theta}=0,
 \quad
 \int_{\Theta_D} h_r\,r\,\dd\theta=Q_2,
\label{eq:2d_heat}\\
 &-V\left(\frac{\partial w}{\partial r}\sin\theta+
\frac{1}{r}\frac{\partial w}{\partial\theta}\cos\theta\right)
=s_{rr}d_{rr}+s_{\theta\theta}d_{\theta\theta}+s_{zz}d_{zz}+2s_{r\theta}d_{r\theta},
\label{eq:2d_work}\\
 &-\alpha V\left(\frac{\partial T}{\partial r}\sin\theta+
\frac{1}{r}\frac{\partial T}{\partial\theta}\cos\theta\right)
 =\frac{1}{r}\frac{\partial(rv_r)}{\partial r}+\frac{1}{r}\frac{\partial v_\theta}{\partial\theta} .
\label{eq:2d_kinematic}
\end{align}
\end{subequations}
Here $Q_2$ is the absorbed power per unit length in the $x_3$ direction, $\Theta_D$ is the angular
interval occupied by the solid, and $h_r$ is the radial heat flux; for a full plane, $\Theta_D$ has
length $2\pi$, while for a half-plane it has length $\pi$, as in the surface-source geometry of
interest here. It is worth drawing attention to Eq.~\eqref{eq:2d_work}, which includes the
$s_{zz}d_{zz}$ contribution, with the index $z$ referring to the out-of-plane direction $x_3$,
required by three-dimensional $J_2$ plastic incompressibility. Note that in plane strain $D_{zz}=0$, yet the corresponding deviatoric rate $d_{zz}=-D_{kk}/3$ need not vanish, in general.

Proceeding as in the three-dimensional case, the two-dimensional heat flux balance is expressed as
\begin{equation}
 \Omega_2 r h_r=Q_2,
 \quad
 h_r=B T^{p}\left(-\frac{\partial T}{\partial r}\right)^k,
\label{eq:2d_flux_balance}
\end{equation}
where $\Omega_2=|\Theta_D|$. For $k\ne1$ and $k+p\ne0$,
\begin{equation}
 T(r)\sim C_2 r^b,\quad
 b=\frac{k-1}{k+p},\quad
 C_2=\left(\frac{Q_2}{\Omega_2B(-b)^k}\right)^{1/(k+p)} .
\label{eq:2d_power_temperature}
\end{equation}
A degeneracy that deserves special attention arises for the important Fourier case $k=1$, where the power-law \emph{ansatz} above breaks down. When, in addition, $p=0$, one recovers instead the standard logarithmic line-source field
\begin{equation}
 T(r)=T_*+\frac{Q_2}{\Omega_2K}\log\frac{R}{r},
\label{eq:2d_log_temperature}
\end{equation}
where $R$ is an outer matching length. When $k=1$ but $p\ne0$, it is now $T^{p+1}$ that appears linearly in it:
\begin{equation}
 T^{p+1}(r)=T_*^{p+1}+(p+1)\frac{Q_2}{\Omega_2B}\log\frac{R}{r},\quad p\ne-1 .
\label{eq:2d_log_temperature_p}
\end{equation}
A word of caution is therefore in order: the statement that $T=\widehat T(\theta)$ when $k=1$ is,
strictly speaking, incomplete. The leading radial power is indeed zero, but the source strength has
not disappeared. Instead, it is carried by a logarithmic factor, and this factor must be tracked carefully in what follows.

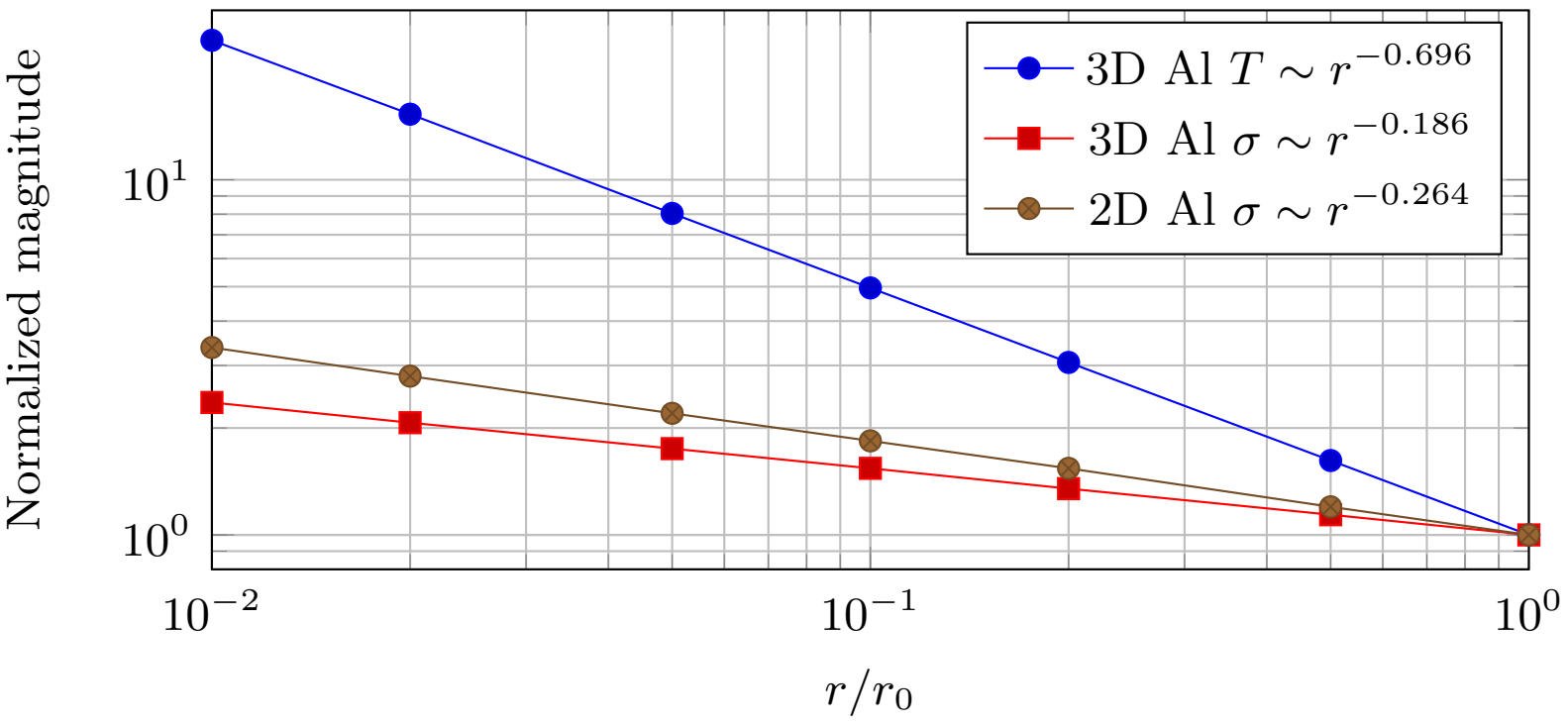
\begin{figure}[t]
\centering
\begin{tikzpicture}
\begin{axis}[
    font=\footnotesize,
    width=0.82\textwidth,
    height=0.42\textwidth,
    xmode=log,ymode=log,
    xlabel={$r/r_0$},
    ylabel={Normalized magnitude},
    xmin=0.01,xmax=1,
    ymin=0.8,ymax=30,
    legend style={at={(0.98,0.98)},anchor=north east},
    grid=both,
]
\addplot coordinates {(0.01,24.7) (0.02,15.3) (0.05,8.04) (0.1,4.96) (0.2,3.06) (0.5,1.62) (1,1)};
\addplot coordinates {(0.01,2.36) (0.02,2.07) (0.05,1.75) (0.1,1.54) (0.2,1.35) (0.5,1.14) (1,1)};
\addplot coordinates {(0.01,3.37) (0.02,2.80) (0.05,2.20) (0.1,1.84) (0.2,1.54) (0.5,1.20) (1,1)};
\legend{3D Al $T\sim r^{-0.696}$, 3D Al $\sigma\sim r^{-0.186}$, 2D Al $\sigma\sim r^{-0.264}$}
\end{axis}
\end{tikzpicture}
\caption{Example radial power scalings normalized at $r=r_0$ for the pure aluminum data. The temperature curve is the three-dimensional point-source result; the two-dimensional Fourier temperature is logarithmic and is therefore not represented by a power-law temperature curve. The 2D stress curve shows its leading power factor, with logarithmic corrections absorbed into the local amplitude. The ideal point or line source is singular as $r\to0$, but in a physical process the beam radius, powder length scale and melt-pool dimensions replace the lower cutoff.}%
\label{fig:radial_scaling}
\end{figure}

For the mechanical fields we again adopt a similarity ansatz analogous to Eq.~\eqref{eq:3d_ansatz},
\begin{equation}
 v_i=r^a\widehat v_i(\theta), \quad 
 T=r^b\widehat T(\theta), \quad 
 w=r^c\widehat w(\theta),\quad
 s_{ij}=r^d\widehat s_{ij}(\theta), \quad
 P=r^e\widehat P(\theta).
\label{eq:2d_ansatz}
\end{equation}
with the understanding, following the caution just given, that $b=0$ in the Fourier line-source case and that logarithmic factors multiply the leading powers. Because the exponent balances are identical to those of Eqs.~\eqref{eq:balance_momentum}--\eqref{eq:balance_kinematics}, the same relations carry over unchanged,
\begin{equation}
 a=b,
 \quad
 c=\frac{b(m+1+l)-m}{1-\nbar},
 \quad
 d=e=c-b .
\label{eq:2d_exponents}
\end{equation}
In particular, for $k=1$ the power exponent vanishes, $b=0$, and
\begin{equation}
 a=0,
 \quad
 c=d=e=-\frac{m}{1-\nbar}=-(n+1)m,
\label{eq:2d_fourier_exponents}
\end{equation}
up to the logarithmic temperature factors already discussed. It follows that, for $m>0$ and any $n\ge0$, the plastic work and stress are singular as $r\to0$ in the ideal line-source model, decaying away from the source, whereas in the rate-independent limit $m=0$ the leading powers vanish and the fields are instead controlled entirely by the angular problem and by the logarithmic thermal factors. Figure~\ref{fig:radial_scaling} illustrates the resulting radial scalings for aluminum.

For completeness, we record the angular rates associated with the ansatz of Eq.~\eqref{eq:2d_ansatz}:
\begin{subequations}
\begin{align}
 \widehat D_{rr}&=a\widehat v_r,\label{eq:Drr_hat}\\
 \widehat D_{\theta\theta}&=\widehat v_r+\widehat v_\theta',\label{eq:Dtt_hat}\\
 \widehat D_{r\theta}&=\frac{1}{2}\left(\widehat v_r'+(a-1)\widehat v_\theta\right),\label{eq:Drt_hat}\\
 \widehat D_{kk}&=(a+1)\widehat v_r+\widehat v_\theta'.\label{eq:Dkk_hat}
\end{align}
\end{subequations}
In these equations, and throughout the remainder of this section, a prime $(\cdot)'$ denotes the derivative with respect to $\theta$. As before, the plastic rates follow by subtracting the spherical part,
\begin{equation}
 \widehat d_{rr}=\widehat D_{rr}-\frac{1}{3}\widehat D_{kk}, \quad
 \widehat d_{\theta\theta}=\widehat D_{\theta\theta}-\frac{1}{3}\widehat D_{kk},\quad
 \widehat d_{zz}=-\frac{1}{3}\widehat D_{kk}, \quad
 \widehat d_{r\theta}=\widehat D_{r\theta} .
\label{eq:plane_strain_dev}
\end{equation}
With these definitions, the kinematic equation becomes
\begin{equation}
 (a+1)\widehat v_r+\widehat v_\theta'
 =-\alpha V\left(b\widehat T\sin\theta+\widehat T'\cos\theta\right),
\label{eq:2d_angular_kinematic}
\end{equation}
valid for a power-law temperature field. It bears emphasis that this equation must \emph{not} be specialized to the Fourier line source simply by setting $b=0$: doing so would discard the logarithmic driving term altogether. Instead, for $k=1$ we define the positive local logarithmic gradient amplitude at a matching radius $r_0$,
\begin{equation}
 G_0=-r_0 T_r(r_0)
 =\frac{Q_2}{\Omega_2B}T(r_0)^{-p},
\label{eq:2d_log_gradient_amplitude}
\end{equation}
so that, for the similarity field alone, the logarithmic Fourier line-source constraint would read $\widehat v_r+\widehat v_\theta'=\alpha V G_0\sin\theta$. The Fourier line source has, however, a second peculiarity. Its velocity exponent $a=0$ coincides with that of a rigid translation, and the velocity field may then contain the resonant term $\bvec U\log(r/r_0)$, with $\bvec U$ a constant vector, whose gradient is homogeneous of degree $-1$, just like the rest of the rate of deformation. We write, accordingly,
\begin{equation}
 \bv=\bvec U\log\frac{r}{r_0}+\widehat{\bv}(\theta),
\label{eq:2d_log_velocity}
\end{equation}
which modifies the angular rates~\eqref{eq:Drr_hat}--\eqref{eq:Drt_hat} into
\begin{equation}
 \widehat D_{rr}=U_r,\quad
 \widehat D_{\theta\theta}=\widehat v_r+\widehat v_\theta',\quad
 \widehat D_{r\theta}=\frac{1}{2}\left(\widehat v_r'-\widehat v_\theta+U_\theta\right),
\label{eq:2d_log_rates}
\end{equation}
where $U_r=U_1\cos\theta+U_2\sin\theta$ and $U_\theta=-U_1\sin\theta+U_2\cos\theta$ are the polar components of $\bvec U$, and the kinematic constraint into
\begin{equation}
 U_r+\widehat v_r+\widehat v_\theta'=\alpha V G_0\sin\theta.
\label{eq:2d_log_angular_kinematic}
\end{equation}
The two components of $\bvec U$ are additional unknowns of the angular problem. They are the kinematic counterpart of the logarithmic temperature and, as shown in Section~\ref{subsec:angular_solution_2d}, they are precisely what makes the traction-free conditions on both free-surface rays compatible with the remaining angular equations. In the numerical computations below we use the normalization $\alpha V G_0=1$, which absorbs the slow radial logarithmic factor at $r_0$ while avoiding the error, tempting but incorrect, of setting the thermal driving term to zero. With this in place, the work equation becomes
\begin{equation}
 -V\left(c\widehat w\sin\theta+\widehat w'\cos\theta\right)=\widehat s_{rr}\widehat d_{rr}+\widehat s_{\theta\theta}\widehat d_{\theta\theta}
+\widehat s_{zz}\widehat d_{zz}+2\widehat s_{r\theta}\widehat d_{r\theta}.
\label{eq:2d_angular_work}
\end{equation}
and the constitutive equations are again given by Eq.~\eqref{eq:flow_law_explicit}, now with hatted quantities. The momentum equations, for their part, reduce to
\begin{subequations}
\begin{align}
 (d+1)\widehat s_{rr}+\widehat s_{\theta r}'-\widehat s_{\theta\theta}+e\widehat P&=0,\label{eq:2d_ang_mom_r}\\
 (d+1)\widehat s_{r\theta}+\widehat s_{\theta\theta}'+\widehat s_{\theta r}+\widehat P'&=0.\label{eq:2d_ang_mom_theta}
\end{align}
\end{subequations}
For a power-law temperature, Eqs.~\eqref{eq:2d_angular_kinematic}-\eqref{eq:2d_ang_mom_theta} together form the complete angular system. In the Fourier line-source problem, on the other hand, Eqs.~\eqref{eq:2d_log_velocity}--\eqref{eq:2d_log_angular_kinematic} take the place of the rates~\eqref{eq:Drr_hat}--\eqref{eq:Drt_hat} and of Eq.~\eqref{eq:2d_angular_kinematic}, and the remaining logarithmic temperature factors are evaluated once, at the matching radius, and absorbed into the normalized amplitudes.

\subsection{Closed-form angular solution of the two-dimensional problem}%
\label{subsec:angular_solution_2d}

The angular problem of the Fourier line source admits a closed-form solution. The traction-free conditions $\widehat\sigma_{\theta\theta}=\widehat\sigma_{r\theta}=0$ must hold on both free-surface rays $\theta=\pm\pi/2$, and we seek a solution in which they hold, in fact, at every angle. Let us consider the velocity field
\begin{equation}
 \bv=\frac{\alpha VG_0}{2}\left(\log\frac{r}{r_0}\,\bvec e_2-\theta\,\bvec e_1\right),
\label{eq:2d_exact_velocity}
\end{equation}
that is, $\bvec U=(0,\alpha VG_0/2)$ and $\widehat{\bv}=-(\alpha VG_0\theta/2)\bvec e_1$ in Eq.~\eqref{eq:2d_log_velocity}. Its rate of deformation is an in-plane isotropic expansion,
\begin{equation}
 \bvec D=\frac{\alpha VG_0\sin\theta}{2r}\left(\bvec e_1\otimes\bvec e_1+\bvec e_2\otimes\bvec e_2\right),
\label{eq:2d_exact_rate}
\end{equation}
which satisfies the kinematic constraint~\eqref{eq:2d_log_angular_kinematic} and is compatible because $x_2/r^2$ is a harmonic function. Hence,
\begin{equation}
 \widehat d_{rr}=\widehat d_{\theta\theta}=\frac{\alpha VG_0}{6}\sin\theta,\quad
 \widehat d_{zz}=-\frac{\alpha VG_0}{3}\sin\theta,\quad
 \widehat d_{r\theta}=0,\quad
 \widehat\gammadot=\frac{\alpha VG_0}{\sqrt3}\left|\sin\theta\right|,
\label{eq:2d_exact_dev}
\end{equation}
and the flow law~\eqref{eq:flow_law_explicit} gives $\widehat s_{r\theta}=0$ and
\begin{equation}
 \widehat s_{rr}=\widehat s_{\theta\theta}=-\frac{1}{2}\widehat s_{zz}=\frac{\widehat\tau}{\sqrt3}\,\mathrm{sgn}(\sin\theta),
 \qquad
 \widehat\tau=A\,\widehat w^{\nbar}\widehat\gammadot^{\,m},
\label{eq:2d_exact_stress}
\end{equation}
where $\widehat\tau$ is the angular part of the effective shear stress~\eqref{eq:effective_def}, and the slowly varying factor $T^l$ has been evaluated at the matching radius and absorbed into $A$, so that $\widehat T=1$. The solution is written in dimensional form: the amplitude $\alpha VG_0$ is kept explicit, and $A$ and $V$ enter through Eq.~\eqref{eq:2d_exact_work}. With $\widehat s_{rr}=\widehat s_{\theta\theta}$ and $\widehat s_{r\theta}=0$, and recalling that $d=e$, the momentum equations~\eqref{eq:2d_ang_mom_r}-\eqref{eq:2d_ang_mom_theta} reduce to $d\,(\widehat s_{rr}+\widehat P)=0$ and $(\widehat s_{\theta\theta}+\widehat P)'=0$, both of which are satisfied by
\begin{equation}
 \widehat P=-\widehat s_{rr} .
\label{eq:2d_exact_pressure}
\end{equation}
The in-plane stresses $\widehat\sigma_{rr}$, $\widehat\sigma_{\theta\theta}$ and $\widehat\sigma_{r\theta}$ vanish then identically, the free-surface conditions hold on both rays, and the only nonzero stress component is the longitudinal one,
\begin{equation}
 \widehat\sigma_{33}=\widehat s_{zz}+\widehat P=-\sqrt3\,\widehat\tau\,\mathrm{sgn}(\sin\theta) .
\label{eq:2d_exact_sigma33}
\end{equation}
Let us stress that this construction does not depend on the magnitude of the flow stress: Eqs.~\eqref{eq:2d_exact_velocity}--\eqref{eq:2d_exact_sigma33} hold for any positive viscosity, whatever its dependence on temperature and plastic work. The material around the line source thus flows under uniaxial stress along the line direction, at the current flow stress, $\sqrt3\,\tau$ being the effective (von Mises) stress, in compression ahead of the source ($\theta>0$) and in tension behind it ($\theta<0$). Directly below the source, at $\theta=0$, the strain rate vanishes and $\widehat\sigma_{33}$ changes sign continuously, but steeply, as $|\sin\theta|^m$.

The plastic work follows in closed form as well. Since $\widehat s_{ij}\widehat d_{ij}=\widehat\tau\,\widehat\gammadot$, the work equation~\eqref{eq:2d_angular_work} becomes, for $u=\widehat w^{1/(n+1)}$, the linear equation
\begin{equation}
 u'\cos\theta-m\,u\sin\theta=-\frac{A}{(n+1)V}\,\widehat\gammadot^{\,m+1},
\end{equation}
whose only solution bounded at the leading ray $\theta=\pi/2$ is
\begin{equation}
 \widehat w(\theta)=\left[\frac{A}{(n+1)V\cos^m\theta}\int_\theta^{\pi/2}\widehat\gammadot^{\,m+1}(t)\cos^{m-1}t\,\dd t\right]^{n+1} .
\label{eq:2d_exact_work}
\end{equation}
The plastic work is regular ahead of the source and diverges at the trailing ray as $\widehat w\sim\cos^{-|c|}\theta$, with $|c|=(n+1)m$, because the material that reaches the trailing ray has accumulated the dissipation of the entire angular range. Accordingly, $\widehat\tau$ and $\widehat\sigma_{33}$ diverge there as $\cos^{-\kappa}\theta$, with $\kappa=|c|\nbar=nm$, a weak singularity: $\kappa=0.010$, $0.017$ and $0$ for Pure Al, Iron and OFHC Cu, respectively.

It is worth noting the role of $\bvec U$ in this solution. Without it, $\widehat D_{rr}=a\widehat v_r$ vanishes identically for $a=0$, the normal rates are fixed by the kinematic constraint, $\widehat d_{rr}=-\widehat d_{\theta\theta}/2=-(\alpha VG_0/3)\sin\theta$, and the angular problem has two fewer unknowns than conditions: the traction-free conditions cannot be met on both rays. We have verified this numerically, solving Eqs.~\eqref{eq:2d_log_angular_kinematic}--\eqref{eq:2d_ang_mom_theta} by Chebyshev collocation, from a generic initial guess, with traction-free conditions on both rays. The plastic work is not collocated but computed by quadrature, since the substitution leading to Eq.~\eqref{eq:2d_exact_work} applies to any solution, for which $\widehat s_{ij}\widehat d_{ij}=A\widehat w^{\nbar}\widehat\gammadot^{\,m+1}$. With $\bvec U$ as an unknown, the collocation solution converges to Eqs.~\eqref{eq:2d_exact_velocity}--\eqref{eq:2d_exact_work} for the three materials: at degree $32$, $U_2/(\alpha VG_0)=0.49996$, $0.49994$ and $0.49994$, and the maximum error in $\widehat s_{rr}$ is $1.9\times10^{-3}$, $2.4\times10^{-3}$ and $2.3\times10^{-3}$ for Pure Al, Iron and OFHC Cu, respectively. This does not prove that the closed-form solution is unique, but no other solution was found. For OFHC Cu, with $\bvec U=\bvec 0$, the RMS residual stalls at $0.12$; and if the conditions at the trailing ray are dropped, the system can be solved, but the solution leaves tractions $\widehat\sigma_{r\theta}=1.26$ and $\widehat\sigma_{\theta\theta}=-1.98$ on the free surface behind the source, larger than the deviatoric stresses themselves.

Finally, since the closed-form field has zero in-plane traction on every surface, it also solves the plane-strain problem in physical space on any bounded region with traction-free boundaries, and we have used this property for an independent check using finite elements. On the half annulus $0.1\le r/r_0\le1$, $x_1\ge0$, traction free on its whole boundary, we solved the equations of Section~\ref{sec:2d} with Taylor-Hood elements, using the library scikit-fem~\cite{GustafssonMcBain2020}, prescribing the plastic work from Eq.~\eqref{eq:2d_exact_work} and removing the rigid motions by fixing the velocity at two nodes. For a given plastic-work field this problem has a unique solution, up to a rigid motion, because the flow potential~\eqref{eq:plastic_potential_power} is strictly convex in the rate of deformation. On three meshes of $20\times41$, $40\times81$ and $80\times161$ nodes in the radial and angular directions, the in-plane stresses decrease, relative to the maximum of $|\widehat\sigma_{33}|$, from about $5\times10^{-2}$ to $2\times10^{-3}$ for the three materials, the error in $\widehat\sigma_{33}$ from about $3\times10^{-2}$ to $1.5\times10^{-3}$, and the error in the rate of deformation from $8\times10^{-3}$ to $3\times10^{-4}$. These errors are measured in $0.15\le r/r_0\le0.9$, at angles more than $0.05$ from the depth axis and from the free surface, since the strain rate vanishes on the depth axis; the flow law is regularized by replacing $\gammadot^2$ with $\gammadot^2+10^{-10}$, which matters only near that axis.

\begin{figure}[t]
\centering
\includegraphics[width=\columnwidth]{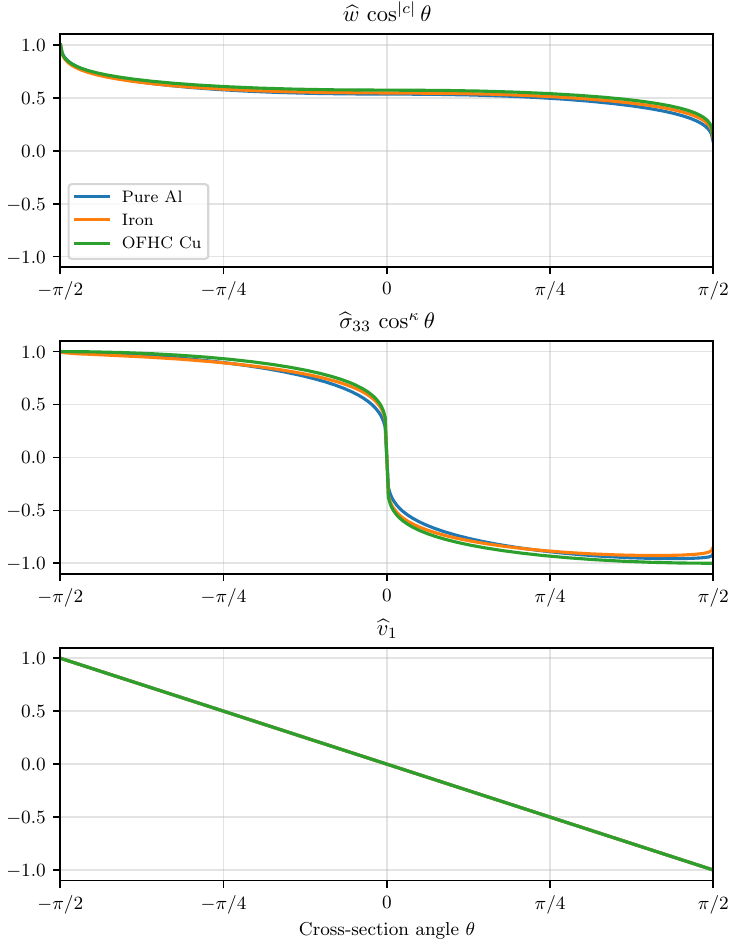}
\caption{Closed-form angular functions for the two-dimensional line-source problem, Eqs.~\eqref{eq:2d_exact_velocity}--\eqref{eq:2d_exact_work}: regular part of the plastic work, $\widehat w\cos^{|c|}\theta$, longitudinal stress $\widehat\sigma_{33}\cos^{\kappa}\theta$, and velocity $\widehat v_1$. The in-plane stresses vanish identically, and $\widehat v_2=0$ apart from the logarithmic translation. The angle satisfies $x_1=r\cos\theta$ and $x_2=r\sin\theta$, so $\theta=0$ is the depth direction and $\theta=-\pi/2$, $\theta=\pi/2$ are the free surface behind and ahead of the source. Each curve is normalized by its maximum absolute value.}%
\label{fig:2d_angular_fields}
\end{figure}

Figure~\ref{fig:2d_angular_fields} shows the closed-form angular functions for the three materials of Table~\ref{tab:material_constants}. Even though the angular temperature amplitude is uniform in the Fourier line-source limit, $\widehat T=1$, thermal expansion does drive the mechanical fields: the logarithmic radial derivative contributes the angular factor $\sin\theta$ to the moving-source derivative, and this factor sets the sign of the longitudinal stress on either side of the depth direction.

\begin{figure}[ht]
\centering
\includegraphics[width=\columnwidth]{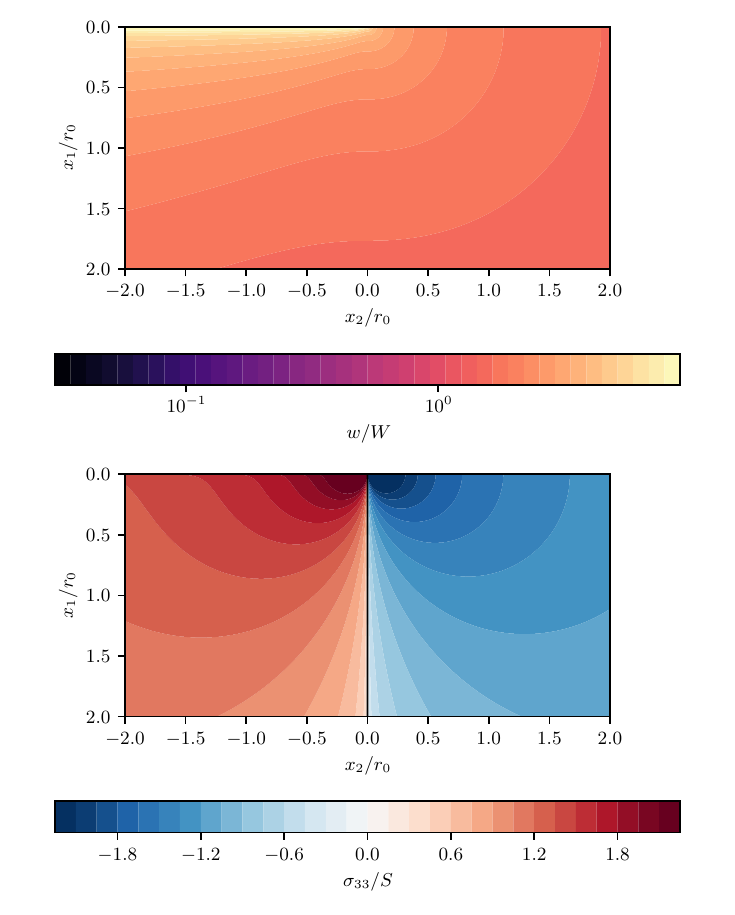}
\caption{Similarity fields of the two-dimensional line source, with the radial powers of
Eq.~\eqref{eq:2d_ansatz} restored: plastic work $w/W$ (top, logarithmic scale) and longitudinal
stress $\sigma_{33}/S$ (bottom), the black line marking $\sigma_{33}=0$. The in-plane stresses
vanish identically, so $\sigma_{33}$ is the only nonzero component. The source is at the origin,
it advances toward $x_2>0$ and $x_1$ is the depth. Pure Al; lengths in units of the reference
length $r_0$.}%
\label{fig:2d_field_maps}
\end{figure}

The same reconstruction can be carried out for the line source, Fig.~\ref{fig:2d_field_maps}, and
the contrast with the point source is immediate. The plastic work diverges at the trailing ray
$\theta=-\pi/2$ alone; at the leading one it stays bounded, because the
quadrature~\eqref{eq:2d_exact_work} vanishes there at the same rate as $\cos^m\theta$. The
singular set of the two-dimensional problem is thus a ray of the free surface, and not an isolated
line as in three dimensions. The longitudinal stress again changes sign across the depth axis,
with $\sigma_{33}/S=-1.415$ at $\theta=\pi/4$ and $+1.423$ at $\theta=-\pi/4$, both at a distance
$r_0$ from the source; the near antisymmetry is inherited
from Eq.~\eqref{eq:2d_exact_sigma33}, whose only dependence on the side of the depth axis is
through $\mathrm{sgn}(\sin\theta)$.

\section{Comparison with the Rosenthal solution}%
\label{sec:rosenthal}

As mentioned in Section~\ref{sec:introduction}, the classical reference for moving heat sources is
Rosenthal's welding solution~\cite{Rosenthal1941}. The latter is the exact steady-state field of the linear advection-diffusion equation for a source translating at constant speed $V$ through a medium with ordinary Fourier conductivity $K$ and thermal diffusivity $\chi=K/(\rho\bar{c})$. In this section, we compare that solution, restricting attention to the thermal field alone, against the near-source asymptotic fields obtained in Sections~\ref{sec:3d} and~\ref{sec:2d}.

Working, as before, in a frame translating with the source, and adopting the same half-space, insulated free-surface convention as Fig.~\ref{fig:geometry} ($\Omega_3=2\pi$), Rosenthal's point-source (``thick-plate'') solution reads
\begin{equation}
 T-T_{\mathrm{amb}}=\frac{Q}{2\pi K r}\exp\!\left[-\frac{V(r+x_2)}{2\chi}\right] ,
\label{eq:rosenthal_3d}
\end{equation}
where $x_2$ is, as usual, the coordinate along the scan direction. Along the half-plane employed in Section~\ref{sec:2d} ($\Omega_2=\pi$), the corresponding line-source solution is instead
\begin{equation}
 T-T_{\mathrm{amb}}=\frac{Q_2}{\pi K}\exp\!\left(-\frac{Vx_2}{2\chi}\right)\mathrm K_0\!\left(\frac{Vr}{2\chi}\right) ,
\label{eq:rosenthal_2d}
\end{equation}
with $T_{\mathrm{amb}}$ the ambient temperature and $\mathrm K_0$ the modified Bessel function of the second kind.

Both expressions recover the present near-source asymptotic fields in the ordinary-Fourier limit, and it is instructive to see exactly how. As $Vr/\chi\to0$, the exponential factor in Eq.~\eqref{eq:rosenthal_3d} tends to one, so that $T-T_{\mathrm{amb}}\to Q/(2\pi Kr)$, which is precisely the $k=1$, $p=0$ specialization of Eq.~\eqref{eq:3d_temperature}. Likewise, since $\mathrm K_0(z)\sim-\log(z/2)-\gamma$ as $z\to0$, with $\gamma$ Euler's constant, Eq.~\eqref{eq:rosenthal_2d} reduces to $T-T_{\mathrm{amb}}\sim\dfrac{Q_2}{\pi K}\log(1/r)$ plus an additive constant, matching the logarithmic field~\eqref{eq:2d_log_temperature} with $\Omega_2=\pi$. In this sense the present near-source similarity fields are nothing but the inner limit of Rosenthal's solution, $Vr/\chi\to0$: they are recovered exactly once advection becomes subordinate to conduction at the length scale considered, which is precisely the regime the asymptotic analysis is designed to target.

The two solutions nonetheless differ in two ways. First, Rosenthal's field assumes ordinary linear
Fourier conduction throughout, and consequently has no counterpart for the power-law exponents
$b=(k-2)/(k+p)$ (3D) and $b=(k-1)/(k+p)$ (2D) derived here for $k\ne1$ or $p\ne0$; these are true
generalizations, a have no classical counterpart to compare against. Second, Rosenthal's field is the exact solution of the full linear problem at every $r$, bounded and regular everywhere except at the source itself, whereas the fields obtained here are leading-order inner approximations, valid only for $r$ small compared with the advective length $\chi/V$. The advective regularization built into Eqs.~\eqref{eq:rosenthal_3d}--\eqref{eq:rosenthal_2d} becomes significant at length scales of order $\chi/V$, and this sets the range of validity of the near-source fields. Along the transverse ray $x_2=0$, Eq.~\eqref{eq:rosenthal_3d} differs from the pure-conduction field by the factor $\exp(-Vr/2\chi)$, so that the two agree to within $10\%$ for $r\lesssim0.2\,\chi/V$; ahead of the source, at $x_2=r$, the bound is $r\lesssim0.1\,\chi/V$. The situation behind the source is different. Along the wake, $x_2=-r$, the exponential factor equals one, and the conduction field is exact at every distance; near the wake line, $r+x_2\simeq\zeta^2/(2r)$, with $\zeta$ the distance to the line, and the agreement to within $10\%$ extends to the paraboloidal region $\zeta^2\lesssim0.4\,\chi r/V$. The line source offers no such simplification: Eq.~\eqref{eq:rosenthal_2d} departs from the logarithmic law by $10\%$ at $r\simeq0.2\,\chi/V$, both ahead of and behind the source.

These bounds must be compared with the melt-pool radius, which provides the inner cutoff of the similarity fields. For the constants of Table~\ref{tab:material_constants}, the thermal diffusivity is $\chi=6.8\times10^{-5}$, $1.6\times10^{-5}$ and $1.1\times10^{-4}\,$m$^2$/s for Pure Al, Iron and OFHC Cu, respectively. At the scan speeds of laser powder-bed fusion, $V\approx0.5$--$2\,$m/s, the bound $0.2\,\chi/V$ ranges from about $2\,\mu$m (Iron at $2\,$m/s) to $50\,\mu$m (OFHC Cu at $0.5\,$m/s), below or comparable to melt-pool radii of $50$--$100\,\mu$m~\cite{DebRoy2018}. In this regime, the conduction-dominated fields describe the solid only within the paraboloidal region around the wake. At the scan speeds of directed-energy deposition and welding, $V\approx5$--$20\,$mm/s, the same bound ranges from $0.7$ to $5\,$mm for Pure Al and OFHC Cu, beyond melt-pool radii of $0.5$--$1\,$mm, whereas for Iron, whose diffusivity is the lowest, it ranges from $0.2$ to $0.7\,$mm. The asymptotic fields are therefore best suited to deposition processes with moderate scan speeds and, in laser powder-bed fusion, to the wake behind the source, where the residual stress develops. \added{The heat losses through the free surface do not restrict this range further: as shown in Section~\ref{sec:3d}, they introduce the length $K/h$, which, even for $h=10^3\,$W/(m$^2$K), exceeds $55\,$mm for the three materials.}

\begin{figure}[t]
\centering
\includegraphics[width=\columnwidth]{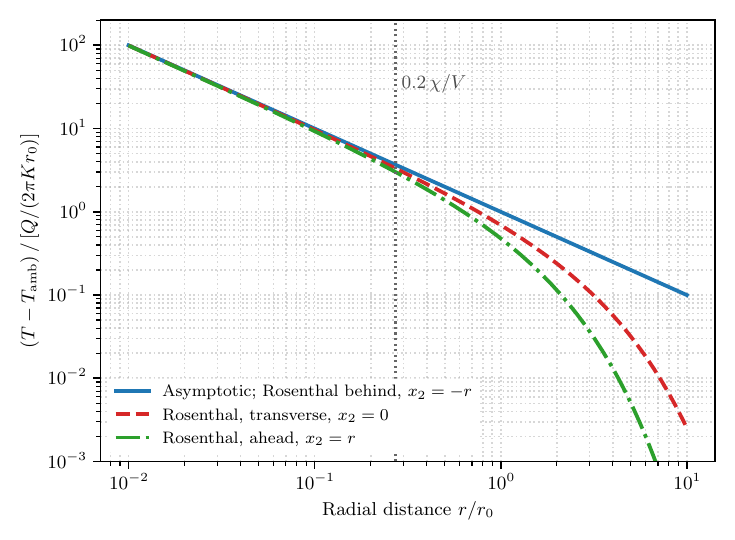}
\caption{Three-dimensional point-source temperature field for the same absorbed power: the asymptotic power law $T-T_{\mathrm{amb}}=Q/(\Omega_3Kr)$ (solid) compared with Rosenthal's point-source solution, Eq.~\eqref{eq:rosenthal_3d}, along the transverse ray $x_2=0$ (dashed) and ahead of the source, $x_2=r$ (dash-dotted); behind the source, $x_2=-r$, Rosenthal's solution coincides with the power law. Pure Al, $V=0.5\,$m/s, $r_0=100\,\mu$m; the dotted line marks $r=0.2\,\chi/V$.}%
\label{fig:rosenthal_3d}
\end{figure}

\begin{figure}[t]
\centering
\includegraphics[width=\columnwidth]{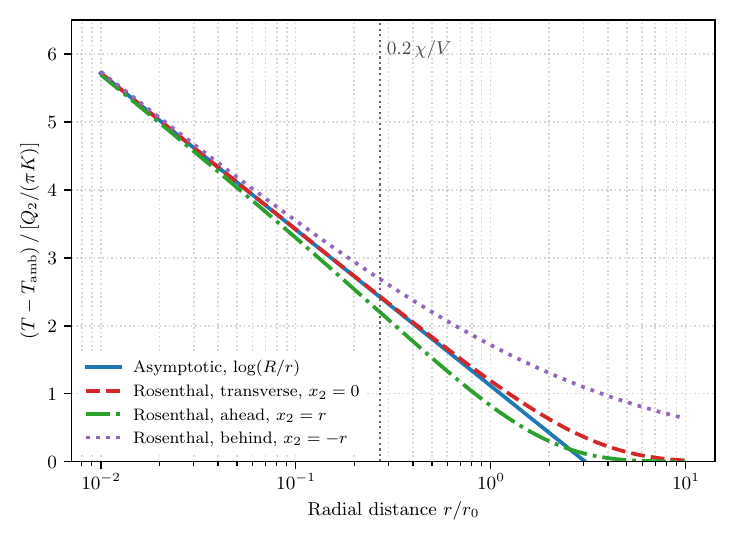}
\caption{Two-dimensional line-source temperature field for the same absorbed line power: the asymptotic logarithmic law $T-T_{\mathrm{amb}}=Q_2\log(R/r)/(\Omega_2K)$, with $R=4e^{-\gamma}\chi/V$ (solid), compared with Rosenthal's line-source solution, Eq.~\eqref{eq:rosenthal_2d}, along the transverse ray $x_2=0$ (dashed), ahead of the source, $x_2=r$ (dash-dotted), and behind it, $x_2=-r$ (dotted). Pure Al, $V=0.5\,$m/s, $r_0=100\,\mu$m; the vertical gray line marks $r=0.2\,\chi/V$.}%
\label{fig:rosenthal_2d}
\end{figure}

Figures~\ref{fig:rosenthal_3d} and~\ref{fig:rosenthal_2d} compare the two solutions for the same absorbed power, using the pure-Al data of Table~\ref{tab:material_constants}, $V=0.5\,$m/s and the reference length $r_0=100\,\mu$m, along the transverse ray $x_2=0$, ahead of the source, $x_2=r$, and behind it, $x_2=-r$. For the line source, the matching length of the logarithmic field~\eqref{eq:2d_log_temperature} is fixed by Rosenthal's solution itself: since $\mathrm K_0(z)\simeq\log(2/z)-\gamma$, the two fields coincide as $r\to0$ when $R=4e^{-\gamma}\chi/V$. Close to the source, the asymptotic fields are indistinguishable from Rosenthal's solution along every ray; beyond $r\simeq0.2\,\chi/V$, marked in both figures, advection damps the latter ahead of and beside the source, while, behind the point source, the two fields remain identical at every distance.

\begin{figure}[t]
\centering
\includegraphics[width=\columnwidth]{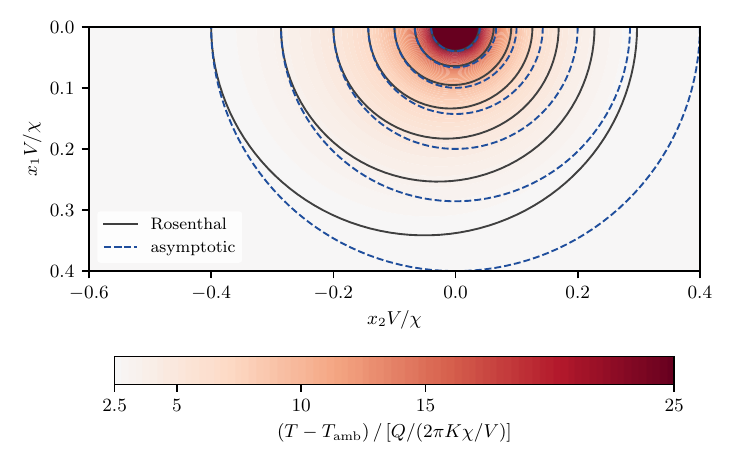}
\caption{Isotherms of the three-dimensional point-source temperature field on the scan plane
$x_3=0$: the asymptotic power law $T-T_{\mathrm{amb}}=Q/(\Omega_3Kr)$ (dashed) and Rosenthal's
solution, Eq.~\eqref{eq:rosenthal_3d} (solid), which also provides the filled field. Lengths are
scaled with the advective length $\chi/V$, so that the figure is independent of the absorbed power
and of the material. The scan direction is $x_2>0$ and $x_1$ is the depth.}%
\label{fig:isotherms_3d}
\end{figure}

\begin{figure}[t]
\centering
\includegraphics[width=\columnwidth]{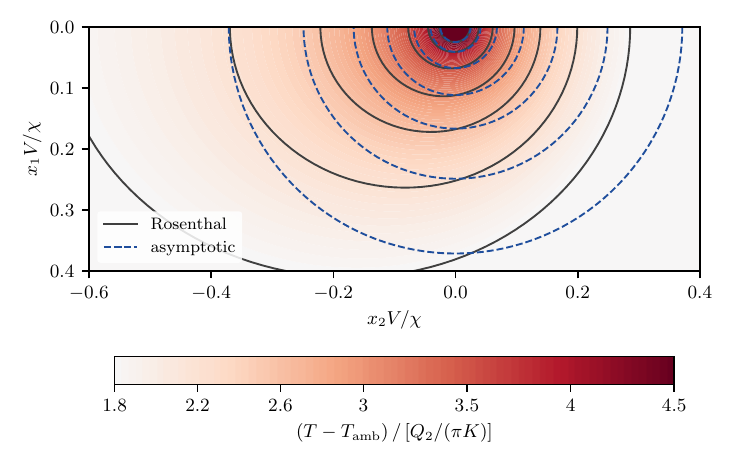}
\caption{Isotherms of the two-dimensional line-source temperature field: the asymptotic
logarithmic law $T-T_{\mathrm{amb}}=Q_2\log(R/r)/(\Omega_2K)$, with $R=4e^{-\gamma}\chi/V$
(dashed), and Rosenthal's solution, Eq.~\eqref{eq:rosenthal_2d} (solid), which also provides the
filled field. Lengths are scaled with the advective length $\chi/V$. The source advances toward
$x_2>0$ and $x_1$ is the depth.}%
\label{fig:isotherms_2d}
\end{figure}

The comparison can also be drawn over the plane, rather than along individual rays.
Figures~\ref{fig:isotherms_3d} and~\ref{fig:isotherms_2d} show the isotherms of both fields on the
scan plane, with lengths scaled by the advective length $\chi/V$, so that neither the absorbed
power nor the material enters. Since the leading angular temperature is uniform in both problems,
the asymptotic isotherms are concentric, and the figures make the departure of Rosenthal's
teardrops from them plain: the two families are indistinguishable near the source, and separate
ahead of it, where advection sweeps the heat away. The asymmetry discussed above is equally
apparent. For the point source, the two fields agree along the whole wake, and the isotherms meet
again behind the source; the line-source isotherms, by contrast, part company with the circles
both ahead of and behind it.

In summary, then, the present near-source theory should not be regarded as an alternative to Rosenthal's solution, but rather as its inner limit $Vr/\chi\to0$, generalized to power-law conduction: it recovers Rosenthal's field exactly in the ordinary-Fourier, near-source regime, while extending it to $k\ne1$, precisely where the classical solution offers no guidance at all.

\section{Residual stress from the wake fields}%
\label{sec:residual_march}

The similarity fields of Sections~\ref{sec:3d} and~\ref{sec:2d} describe the stress in the process zone, while the material is hot and flowing. The residual stress is what remains once the material has cooled, and it cannot be read directly from them. In fact, the rigid-viscoplastic model by itself leaves no residual stress at all. In the frame of the source, particles move along the lines $x_1,x_3=\mathrm{const}$ with speed $V$, and the strain accumulated by a particle that arrives from far ahead is $\bvec\varepsilon(\bvec x)=V^{-1}\int_{x_2}^{\infty}\bvec D(x_1,\xi,x_3)\,\dd\xi$, an integral that converges because $\bvec D$ decays as $r^{a-1}$ with $a<0$. This strain is compatible: it is the limit, as $L\to\infty$, of the symmetric gradient of $\bvec u_L(\bvec x)=V^{-1}\int_{x_2}^{L}\bv(x_1,\xi,x_3)\,\dd\xi$, since the velocity vanishes far ahead of the source. Far behind the source the thermal strain has returned to zero, so the accumulated plastic strain is compatible: an elastic body that acquired it would be free of stress. A residual stress requires an ingredient that breaks this compatibility, and the most important one is elasticity: as the material cools, its flow stress increases, and part of the thermal contraction is taken up elastically rather than by plastic flow. In this section we add this ingredient in the simplest possible way, as a post-processing of the three-dimensional solution.

\subsection{Streamline integration}

Consider the particle that moves along the line $x_1=\zeta\cos\vartheta$, $x_3=\zeta\sin\vartheta$, at distance $\zeta$ from the wake line. We integrate along its path the elastic-viscoplastic law of Eq.~\eqref{eq:elastic_rate_law},
\begin{equation}
 \Dt s_{ij}=2G\left(d_{ij}-\frac{\gammadot^p}{2\tau}s_{ij}\right),
 \qquad
 \gammadot^p=\left(\frac{\tau}{AT^lw^{\nbar}}\right)^{1/m},
 \qquad
 \Dt w=\tau\gammadot^p,
\label{eq:march}
\end{equation}
with $\Dt=-V\partial_2$, driven by the temperature and the rate of deformation of the similarity solution of Section~\ref{subsec:numerical_angular_solution_3d}, computed at the resolution $(N,M)=(20,10)$. Prescribing the rate of deformation in this way is the usual kinematic assumption of thermal stress analyses in welding: the small hot region is constrained by the surrounding material, and its deformation is imposed on the particle. Since the volumetric rate is entirely thermal, Eq.~\eqref{eq:thermal_dilatation}, only the deviatoric stress is integrated; the pressure is recovered below from equilibrium. The spin terms of the Jaumann rate are neglected, as in Appendix~\ref{app:elastic}.

The elastic modulus introduces a length into the problem. The elastic term in Eq.~\eqref{eq:march} is of order $G\lambda r^{a-1}$, with $\lambda=\alpha VC_3$ the velocity scale of Section~\ref{subsec:numerical_angular_solution_3d}, and the transport term is of order $VSr^{d-1}$. They balance at the radius
\begin{equation}
 r_e=\left(\frac{G\lambda}{VS}\right)^{1/(d-a)} ,
\label{eq:r_elastic}
\end{equation}
and since $d>a$ for the three materials, the plastic rate absorbs the rate of deformation for $r\ll r_e$, where the rigid-viscoplastic solution is recovered, whereas the response is elastic for $r\gg r_e$. With lengths measured in units of $r_e$, the stress in Eq.~\eqref{eq:march} is measured in units of $G\alpha T(r_e)$, the elastic stress of a thermal strain $\alpha T(r_e)$, and no other process parameter remains. A second length is set by the ambient temperature $T_{\mathrm{amb}}=295\,$K: the similarity temperature decreases to $T_{\mathrm{amb}}$ on the sphere $r=r_{\mathrm{amb}}$, with $C_3r_{\mathrm{amb}}^b=T_{\mathrm{amb}}$, beyond which the process leaves the material unaffected. Each particle is therefore integrated from the point where it enters this sphere, ahead of the source, with $s_{ij}=0$ and the plastic work of the similarity solution, to the point where it leaves it, behind the source. The stress at the exit is the stress locked in when the material returns to the ambient temperature. It depends on $\zeta/r_{\mathrm{amb}}$, on $\vartheta$ and on the single process parameter $r_{\mathrm{amb}}/r_e$.

The exit stress is uniform along the wake, but it is not, by itself, in equilibrium. The residual stress is
\begin{equation}
 \bsigma=\bs_{\mathrm{exit}}+\mathbb C:\bvec\varepsilon(\bvec u),
\label{eq:residual_equilibrium}
\end{equation}
where $\mathbb C$ is the isotropic elasticity tensor, with Poisson ratio $0.3$, and $\bvec u=(u_1,u_2,u_3)(x_1,x_3)$ is the displacement of the cross-section, in plane strain ($\varepsilon_{22}=0$, the longitudinal strain being constrained by the surrounding material) with an anti-plane component, that restores equilibrium and the traction-free condition on the surface $x_1=0$. This linear problem is solved with quadratic finite elements on the quarter disk $x_1,x_3\ge0$ of radius $20\,r_{\mathrm{amb}}$, with the symmetry condition on $x_3=0$ and zero displacement on the outer boundary. The ordinary differential equations~\eqref{eq:march} are stiff near the source and are integrated with an implicit Runge-Kutta method; the exit stress is computed on $28\times9$ lines in $(\zeta,\vartheta)$ and interpolated. For the DED processes of Iron and OFHC Cu below, refining both this grid and the finite element mesh changes the residual stresses by less than $0.5\%$ at the wake line and by less than $0.1\,$MPa elsewhere in $\zeta<0.6\,r_{\mathrm{amb}}$.

\subsection{Results}

\begin{figure}[t]
\centering
\includegraphics[width=\columnwidth]{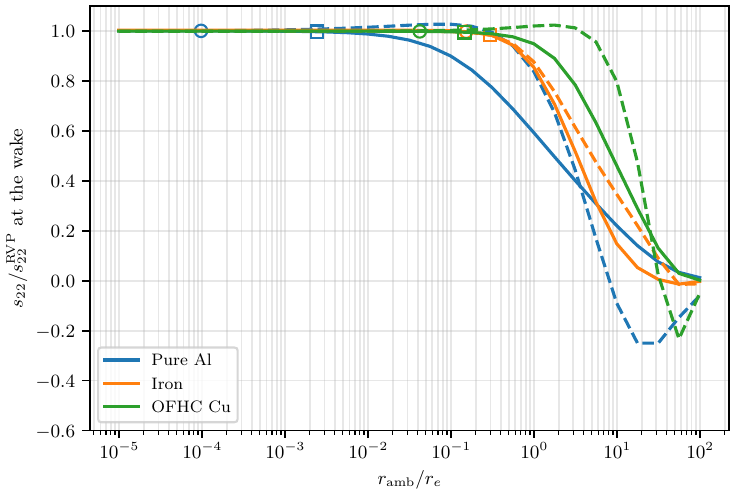}
\caption{Longitudinal deviatoric exit stress next to the wake line ($\zeta=0.01\,r_{\mathrm{amb}}$) as a function of $r_{\mathrm{amb}}/r_e$, relative to the rigid-viscoplastic stress at the same point, below the track ($\vartheta=0$, solid) and at the surface ($\vartheta=\pi/2$, dashed). Symbols: DED (circles) and LPBF (squares) processes of Table~\ref{tab:residual_scales}.}
\label{fig:residual_sweep}
\end{figure}

Figure~\ref{fig:residual_sweep} shows the longitudinal deviatoric exit stress next to the wake line as a function of $r_{\mathrm{amb}}/r_e$, relative to the rigid-viscoplastic stress at the same point. For $r_{\mathrm{amb}}\ll r_e$ the two coincide: the particle is still flowing when it reaches the ambient temperature, and the stress it retains is the rigid-viscoplastic stress at $r_{\mathrm{amb}}$. For $r_{\mathrm{amb}}\gg r_e$ the material becomes elastic well before it has cooled down and the exit stress vanishes. This is a consequence of the prescribed kinematics: for an elastic particle the thermal cycle is reversible, and the strain imposed during heating is recovered during cooling. For OFHC Cu, whose kinematics are antisymmetric under $x_2\to-x_2$ (Section~\ref{subsec:numerical_angular_solution_3d}), the longitudinal rate $d_{22}$ is odd in $x_2$ along every path, and the recovery of the longitudinal strain is exact. The transition between the two regimes, where the ratio equals $1/2$, occurs at $r_{\mathrm{amb}}/r_e=1.8$, $3.3$ and $8.8$ for Pure Al, Iron and OFHC Cu, respectively.

\begin{table*}[t]
\centering
\caption{Residual-stress scales for a directed-energy deposition process (DED, absorbed power $Q=1\,$kW, $V=10\,$mm/s) and a laser powder-bed fusion process (LPBF, $Q=200\,$W, $V=1\,$m/s), with the constants of Table~\ref{tab:material_constants}. The last column is the longitudinal residual stress at the surface, on the track.}%
\label{tab:residual_scales}
\small
\begin{tabular}{@{}llrrrr@{}}
\toprule
Material & Process & $r_e$ (mm) & $r_{\mathrm{amb}}$ (mm) & $r_{\mathrm{amb}}/r_e$ & $\sigma_{22}$ (MPa) \\
\midrule
Pure Al & DED & $4.9\times10^{4}$ & 4.76 & $9.8\times10^{-5}$ & 1.6 \\
Iron & DED & 37.8 & 5.79 & 0.15 & 18.6 \\
OFHC Cu & DED & 30.3 & 1.28 & 0.042 & 11.2 \\
Pure Al & LPBF & 387 & 0.95 & $2.5\times10^{-3}$ & 8.5 \\
Iron & LPBF & 3.91 & 1.16 & 0.30 & 70.7 \\
OFHC Cu & LPBF & 1.74 & 0.26 & 0.15 & 38.9 \\
\bottomrule
\end{tabular}
\end{table*}

Table~\ref{tab:residual_scales} places two representative processes on this curve. In every case $r_{\mathrm{amb}}<r_e$, and the exit stress next to the wake line differs from the rigid-viscoplastic one by less than $2\%$ (Fig.~\ref{fig:residual_sweep}, symbols). With the constants of Table~\ref{tab:material_constants}, the material thus keeps flowing until it has cooled down, and the stress locked in on cooling is the flow stress at the ambient temperature and at the strain rate of the final stage of cooling, distributed according to the wake solution of Section~\ref{subsec:numerical_angular_solution_3d}.

\begin{figure}[t]
\centering
\includegraphics[width=\columnwidth]{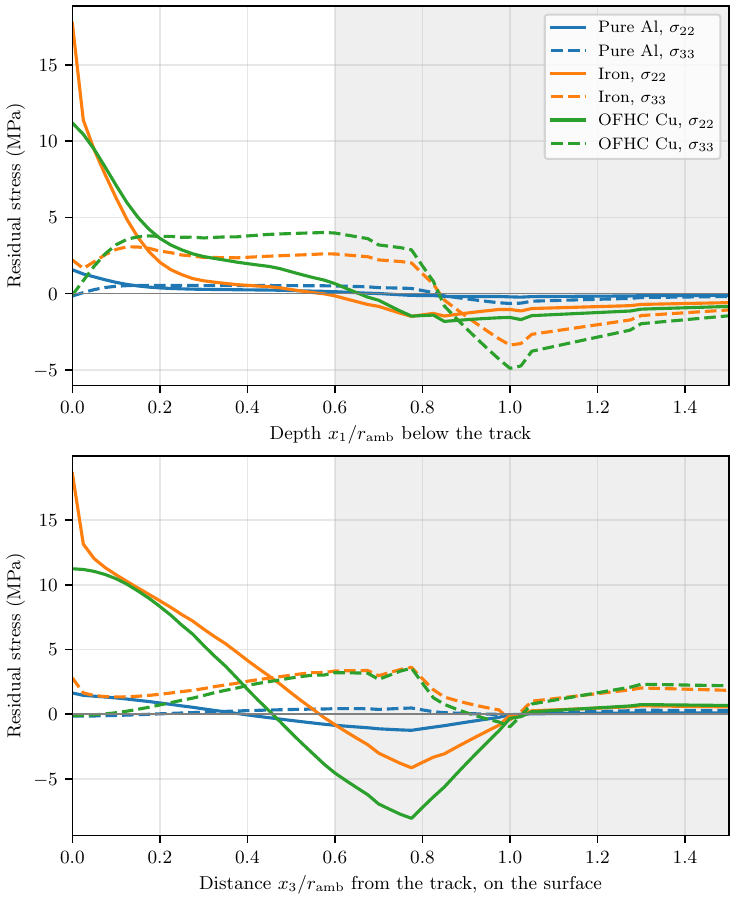}
\caption{Residual stress for the DED process of Table~\ref{tab:residual_scales}, below the track (top) and on the surface (bottom): longitudinal stress $\sigma_{22}$ (solid) and transverse stress $\sigma_{33}$ (dashed). In the shaded region the results are affected by the truncation of the process zone at $r_{\mathrm{amb}}$.}%
\label{fig:residual_profiles}
\end{figure}

Figure~\ref{fig:residual_profiles} shows the equilibrated residual stress for the DED process, below the track and on the surface. The longitudinal stress $\sigma_{22}$ is tensile along the track, with its maximum at the surface, and it falls to a quarter of its peak value, or less, within $0.25\,r_{\mathrm{amb}}$ in depth, whereas along the surface it changes sign at about $0.5\,r_{\mathrm{amb}}$. The transverse stress $\sigma_{33}$ is much smaller, at most $4\,$MPa, unlike the process-zone stress along the wake, in which it is about a third of the longitudinal one (Section~\ref{subsec:numerical_angular_solution_3d}), and the stress normal to the surface vanishes there, as it must. This is the stress pattern usually reported along deposited tracks~\cite{MercelisKruth2006}. For $\zeta\gtrsim0.6\,r_{\mathrm{amb}}$ (shaded) the results are affected by the sharp truncation of the process zone at $r_{\mathrm{amb}}$, and also by the limited validity of the conduction field away from the wake discussed in Section~\ref{sec:rosenthal}.

The magnitudes, on the other hand, are small: between $1.6$ and $71\,$MPa, well below the elastic scale $G\alpha T_{\mathrm{amb}}$, which is $177$, $285$ and $234\,$MPa for the three materials, and below the residual stresses measured in additively manufactured parts, which often approach the yield stress. The reason is clear from the analysis above. Since the stress locked in is the flow stress at the end of cooling, it is set by the constitutive law at room temperature and at strain rates between $10^{-2}$ and $20\,$s$^{-1}$, whereas the power law of Table~\ref{tab:material_constants} was fitted at rates of order $10^5\,$s$^{-1}$, with a rate sensitivity $m\simeq0.2$ that makes the flow stress fall rapidly at low rates. A constitutive law with a rate-independent yield stress at low temperature would raise the flow stress at the end of cooling, which sets the residual stress on the viscous branch of Fig.~\ref{fig:residual_sweep}, and would also reduce $r_e$. Whether the processes then remain on that branch, and how the elastic branch is modified once the prescribed kinematics are no longer those of the rigid-viscoplastic solution, can only be settled with such a law. The rate-sensitive law, moreover, would also relax the stress after the particle has left the process zone, a relaxation we do not follow. The present post-processing should therefore be regarded as a method, which identifies the length $r_e$ and the ratio $r_{\mathrm{amb}}/r_e$ as the parameters that decide whether the residual stress is controlled by the flow stress at the end of cooling or by elastic freezing, rather than as a quantitative prediction for the materials of Table~\ref{tab:material_constants}.

Finally, the same construction does not apply to the line source of Section~\ref{sec:2d}. There, the rate of deformation decays as $r^{-1}$, and its integral along a particle path diverges logarithmically: the residual stress is then controlled by the outer thermal field and not by the near-source solution. Moreover, $d-a=c<0$ for the line source, so that the order of the two regimes separated by $r_e$ is reversed, and the response is elastic close to the source (Appendix~\ref{app:elastic}). In the closed-form solution of Section~\ref{subsec:angular_solution_2d}, moreover, the rate of deformation along every path is odd in $x_2$, so that the strain imposed ahead of the source is exactly recovered behind it.

\section{Implications for residual stress modeling}%
\label{sec:residual_implications}

Before drawing any conclusions, we need to acknowledge the limitations of the similarity fields
obtained in the current work. The similarity solutions capture the high-temperature inelastic response within the moving process zone, and the post-processing of Section~\ref{sec:residual_march} adds to them only the simplest elastic ingredient; the residual stress that remains after cooling depends, in addition, on elastic unloading, on the constraint supplied by previously solidified material, on phase changes, on scan strategy, and on the entire build history. Even so, the exponents derived above are far from academic: they identify the local source terms that any residual-stress calculation, however sophisticated, will eventually have to regularize. Three consequences of this observation are worth drawing out explicitly.

First, the line-source and point-source idealizations turn out to be qualitatively, not just quantitatively, different: a Fourier point source carries a power-law temperature singularity, while a Fourier line source carries a logarithmic one, and this distinction propagates through to the velocity, plastic-work and stress exponents by way of $b$. In the line-source case, moreover, the closed-form solution of Section~\ref{subsec:angular_solution_2d} gives the sign pattern of the process-zone stress directly: the stress is purely longitudinal, with the magnitude of the current flow stress, compressive ahead of the source and tensile behind it. This is the pattern usually invoked to explain the tensile longitudinal residual stress along deposited tracks~\cite{MercelisKruth2006}, here obtained as an exact consequence of the rigid-viscoplastic model. It describes, however, the stress in the process zone and not the residual stress; Section~\ref{sec:residual_march} shows how the latter follows from it once elasticity is restored. The point source leads to the three-dimensional counterpart of this state: along the wake, the stress is a biaxial tension parallel to the free surface, with the longitudinal component two to three times larger than the transverse one (Section~\ref{subsec:numerical_angular_solution_3d}). Second, thermal softening can reduce, and in some cases eliminate altogether, the stress singularity even while temperature and plastic work remain singular; the iron entry in Table~\ref{tab:exponents} is a case in point. Third, and perhaps most important for practice, the singularity of the ideal source is not a defect of the scaling theory but a deliberate reminder that the asymptotic solution requires an inner cutoff to be physically meaningful. In LPBF, that cutoff is set by the laser radius, the powder morphology, the melt-pool dimensions, evaporation physics, and, ultimately, by the loss of validity of the solid viscoplastic model once the liquid region is reached. As shown in Section~\ref{sec:rosenthal}, at the scan speeds of laser powder-bed fusion this cutoff is comparable to, or larger than, the advective length $0.2\,\chi/V$, and the near-source fields then apply only in the wake behind the source; at the lower speeds of directed-energy deposition they apply in a full annulus around the melt pool, at least for the more diffusive alloys.

It is useful, finally, to record the dimensionless scan-speed group that enters the outer matching problem, a P\'eclet number,
\begin{equation}
 \Pe=\frac{VR}{\chi},
 \quad
 \chi=\frac{K}{\rho\bar{c}},
\label{eq:peclet}
\end{equation}
where $R$ is an outer thermal length and $\chi$ is the thermal diffusivity evaluated at a representative temperature. Large values of $\Pe$ emphasize the advective derivative in Eq.~\eqref{eq:moving_derivative}, while small values give correspondingly greater weight to global heat diffusion and boundary conditions. It is worth noting that the local exponents obtained here are themselves independent of $V$, since $V$ multiplies both the thermal-expansion driving term and the plastic-work transport term identically; the scan speed nonetheless reappears, and matters a great deal, in the amplitudes and in the matching length scales.

\section{\added{Comparison with experimental observations and predictions}}
\label{sec:experiments}

\added{We collect in this section the physical trends that follow from the analysis and that can be
compared with experimental observations, together with some predictions that could be verified
experimentally. Since the analysis is local and the material data of
Table~\ref{tab:material_constants} are illustrative, the comparison is qualitative.}

\added{Three trends agree with the observations. First, the process-zone stress is compressive
ahead of the source and tensile behind it ---exactly so for the line source of
Section~\ref{subsec:angular_solution_2d}---, and the residual stress that follows from it is a
longitudinal tension along the track, maximal at the surface, with a transverse component that is
much smaller (Section~\ref{sec:residual_march}). This is the pattern reported along deposited
tracks~\cite{MercelisKruth2006}. Second, the stress locked in on cooling is the flow stress of the
material at the end of cooling, so that the magnitude of the residual stress is controlled by the
flow stress at low temperature. This is consistent with the observation, recalled in
Section~\ref{sec:residual_march}, that the residual stresses measured in additively manufactured
parts often approach the yield stress; the low magnitudes obtained with the constants of
Table~\ref{tab:material_constants} are a consequence of the rate sensitivity of the constitutive
law at low rates. Third, at the scan speeds of laser powder-bed fusion, the isotherms are elongated
behind the source, and only there do they coincide with the near-source field
(Section~\ref{sec:rosenthal}), in agreement with the elongated melt pools observed at high scan
speeds~\cite{DebRoy2018}.}

\added{The analysis also leads to three predictions that could be verified in future experiments.
First, the plastic work, and thus the hardening, concentrates along the wake with an amplitude that
depends on the direction around the wake line, varying by a factor between $2.3$ and $3.0$ for the
materials considered (Section~\ref{subsec:numerical_angular_solution_3d}). Hence, maps of
microhardness, or of the local misorientation measured by electron backscatter diffraction, on cross
sections of single tracks should not be axisymmetric about the axis of the track. Second, the
residual stress is controlled by the flow stress at the end of cooling when $r_{\mathrm{amb}}/r_e$ is
small, and by elastic freezing when it is large, the transition taking place at values between $1.8$
and $8.8$ for the materials of Table~\ref{tab:material_constants} (Figure~\ref{fig:residual_sweep}).
In the first regime, the residual stress should be sensitive to the rate sensitivity of the
material and to the scan speed; in the second one, to the elastic scale $G\alpha T_{\mathrm{amb}}$.
Experiments that vary the absorbed power and the scan speed on a single alloy could locate this
transition. Third, for line sources, such as wide or line-shaped beams, the stress in the process
zone is uniaxial and longitudinal, with the magnitude of the current flow stress, compressive ahead
of the source and tensile behind it.}

\section{Summary and conclusions}
\label{sec:conclusions}

In this article, we have reduced a power-law thermoplastic model to local similarity form for moving concentrated heat sources of the kind encountered in additive manufacturing. It is useful, in closing, to collect the main results and to be equally clear about what remains open. The main results are:
\begin{enumerate}
\item For a $D$-dimensional source, the leading nonlinear conduction balance gives
\begin{equation}
 b=\frac{k-D+1}{k+p},
\end{equation}
with a logarithmic degeneracy when $k=D-1$, including the two-dimensional Fourier line source.
\item The mechanical and plastic-work exponents are
\begin{equation}
 a=b,\quad
 c=\frac{b(m+1+l)-m}{1-\nbar},\quad
 d=e=c-b .
\end{equation}
These formulas separate the effects of heat transport, rate sensitivity, hardening and thermal softening.
\item In the two-dimensional Fourier case ($k=1$), $T$ is not a purely angular function: the power exponent $b=0$ signals a logarithmic radial dependence, which is retained in the thermal-expansion driving term through the local gradient amplitude $G_0$ (Eq.~\eqref{eq:2d_log_gradient_amplitude}), evaluated at a matching radius. The same degeneracy affects the velocity, since $a=0$ is also the exponent of a rigid translation: the velocity field contains the resonant term $\bvec U\log r$ of Eq.~\eqref{eq:2d_log_velocity}, whose two components are additional unknowns of the angular problem.
\item With this term, the two-dimensional angular problem has a closed-form solution (Section~\ref{subsec:angular_solution_2d}): the rate of deformation is an in-plane isotropic expansion, the in-plane stresses vanish identically, and the only stress component is the longitudinal one, $\widehat\sigma_{33}=-\sqrt3\,\widehat\tau\,\mathrm{sgn}(x_2)$, so that the material flows under uniaxial stress, in compression ahead of the source and in tension behind it. The plastic work follows by quadrature and diverges at the trailing ray as $\cos^{-|c|}\theta$. Without the logarithmic translation, the traction-free conditions cannot be satisfied on both free-surface rays.
\item In three dimensions, the plastic work integrates exactly along the characteristics of the transport operator, the great circles through the leading and trailing points (Eq.~\eqref{eq:3d_work_characteristic}). The amplitude of its singularity at the wake depends on the direction around the wake line (it varies by a factor between $2.3$ and $3.0$ for the materials considered) and a numerical method must accommodate this dependence. Collocation in coordinates whose polar axis is the scan direction does so (Section~\ref{subsec:numerical_angular_solution_3d}), and yields angular solutions that converge under refinement, satisfy the traction-free condition on the whole free surface, and pass independent checks of global equilibrium and of the plastic-work integral. Along the wake, the stress is a biaxial tension parallel to the free surface, with the longitudinal component two to three times larger than the transverse one.
\item The near-source fields require the conduction-dominated region, $r\lesssim0.2\,\chi/V$, to extend beyond the melt pool. This holds at the moderate scan speeds of directed-energy deposition, at least for the more diffusive alloys, whereas at the scan speeds of laser powder-bed fusion it holds only in the paraboloidal region around the wake, where the point-source conduction field remains accurate.
\item The residual stress can be estimated by integrating an elastic--viscoplastic particle along the streamlines of the three-dimensional solution and restoring equilibrium in the cross-section of the wake (Section~\ref{sec:residual_march}). The elastic modulus introduces the length $r_e$ of Eq.~\eqref{eq:r_elastic}: if the material returns to the ambient temperature within $r_e$ of the source, the stress locked in is the rigid-viscoplastic flow stress at the end of cooling; if not, it is set by elastic freezing. For the constants of Table~\ref{tab:material_constants} all the processes considered fall in the first regime, and the resulting residual stress is a longitudinal tension along the track, maximal at the surface, whose magnitude is controlled by the low-rate, room-temperature flow stress.
\end{enumerate}

Several extensions suggest themselves quite naturally. The convergence of the three-dimensional solution, although robust, is algebraic rather than spectral: it is limited by a thin layer below the source, where the strain rate of the rate-sensitive material becomes small, and by the local structure of the fields at the trailing point. A simple clustering of the collocation points around the depth axis, through a stretching map of the Chebyshev variable, does not improve the convergence, which suggests that a local analysis of the fields in both regions, and near the wake line in particular, is needed to accelerate it. A finite beam radius or melt-pool radius should also be introduced as an inner boundary condition, so that the ideal source singularity is replaced by a properly matched inner problem, and the Chebyshev-Fourier angular solutions should be compared against finite-element process simulations. Independently of this numerical work, promoting the deviatoric stress to an evolving field (hypoelastic, for instance) rather than slaving it algebraically to the strain-rate direction remains of interest in its own right, together with a consistent treatment of the residual stress as a wake, or history, field, which Section~\ref{sec:residual_march} approximates by a post-processing; the corresponding reformulation of the similarity problem is explored in Appendix~\ref{app:elastic}. The residual-stress estimates of Section~\ref{sec:residual_march} call, above all, for a constitutive law that retains a rate-independent yield stress at low temperature, together with a smooth transition of the thermal field to the ambient temperature.  Finally, temperature-dependent elasticity, phase transformation, repeated scan passes and layer addition must all eventually be incorporated before the local process-zone stress obtained here can be converted into a quantitative residual-stress prediction for a full build.

\section*{Statements and declarations}

\subsection*{Competing interests}
The authors declare no competing interests.

\subsection*{Funding}

M. Ortiz gratefully acknowledges the financial support of the Centre Internacional de M\`etodes Num\`erics a l'Enginyeria (CIMNE) of the Universitat Polit\`ecnica de Catalunya (UPC), Spain, through the UNESCO Chair in Numerical Methods in Engineering. I. Romero acknowledges the support of the Spanish Ministry of Science and Innovation (project PLEC2023-010190).

\subsection*{Data availability}
No experimental datasets were generated or analyzed. The figure data are generated from the closed-form similarity exponents, the numerical solution of the three-dimensional angular problem (Section~\ref{subsec:numerical_angular_solution_3d}), the closed-form solution of the two-dimensional angular problem (Section~\ref{subsec:angular_solution_2d}), the streamline integration of Section~\ref{sec:residual_march}, and the material and process data reported in Tables~\ref{tab:material_constants} and~\ref{tab:residual_scales}.

\subsection*{Code availability}
We provide, as supplementary material, the Python programs that reproduce all the solutions, tables and figures reported here, together with a README file with the instructions needed to run them. They rely on NumPy and SciPy~\cite{Virtanen2020} and, for the finite-element verifications and the cross-section equilibrium, on the finite-element library scikit-fem.

\subsection*{Declaration of generative AI and AI-assisted technologies in the manuscript preparation process}
During the preparation of this work, the authors used Claude to review the manuscript and help with code development. After using this tool/service, the authors reviewed and edited the content as needed and take full responsibility for the content of the published article.

\appendix
\section{Elastic-viscoplastic regularization of the two-dimensional angular problem}
\label{app:elastic}

In the rigid-viscoplastic model of the main text, the deviatoric stress is slaved, instantaneously and algebraically, to the rate of deformation. We record in this appendix an alternative reformulation in which the deviatoric stress is promoted to an evolving field. This is of interest in its own right, since it is the natural route toward treating the residual stress as a wake, or history, field rather than as a leading-order similarity term, and the exponents derived below do not depend on the details of the angular solution. The similarity analysis below does not modify the model or the results of Sections~\ref{sec:3d}--\ref{sec:rosenthal}; the rate law it introduces is used, as a post-processing of the rigid-viscoplastic solution, in Section~\ref{sec:residual_march}.

\subsection{Reformulation}

We retain the flow potential $\Delta$ of Eq.~\eqref{eq:plastic_potential_power}, and its power-law form~\eqref{eq:reduced_powers}, but we no longer require the relation $s_{ij}=\partial\Delta/\partial d_{ij}$ to hold instantaneously. Instead, we split the deviatoric rate of deformation into elastic and plastic parts, $d_{ij}=d_{ij}^e+d_{ij}^p$, let $s_{ij}$ evolve according to a hypoelastic rate law driven by the elastic part, and let the plastic part follow the same power-law flow direction as before, now expressed in terms of the current stress rather than the current rate:
\begin{equation}
 \Dt s_{ij}=2G\left(d_{ij}-d_{ij}^p\right),
 \quad
 d_{ij}^p=\frac{\gammadot^p}{2\tau}s_{ij},
 \quad
 \gammadot^p=\left(\frac{\tau}{AT^lw^{\bar n}}\right)^{1/m},
 \quad
 \tau=\left(\frac{s_{ij}s_{ij}}{2}\right)^{1/2},
\label{eq:elastic_rate_law}
\end{equation}
where $G$ is the shear modulus and $\Dt(\cdot)$ is the objective (Jaumann) rate. At leading order it reduces to $-V\partial_2(\cdot)$, as in Eq.~\eqref{eq:moving_derivative}, because the spin terms are smaller than $V\partial_2\bs$ by a factor of the order of the thermal strain, just like the velocity neglected in that approximation. It is worth checking, before going further, that this reformulation is consistent with the model of the main text rather than an unrelated one: inverting Eq.~\eqref{eq:flow_law_explicit} shows that Eq.~\eqref{eq:elastic_rate_law} reduces to it exactly as $G\to\infty$, because $d_{ij}^p\to d_{ij}$ in that limit. The plastic work is now sourced by the plastic dissipation alone,
\begin{equation}
 w_{,t}+v_iw_{,i}=s_{ij}d_{ij}^p=\tau\gammadot^p .
\label{eq:elastic_work}
\end{equation}
Momentum balance~\eqref{eq:momentum} and the kinematic constraint~\eqref{eq:thermal_dilatation} are left unchanged by this reformulation.

\subsection{Near-source exponents}

As in the main text, we seek a similarity solution, now writing $s_{ij}=r^{d_s}\widehat s_{ij}(\theta)$, with $d_s$ no longer tied a priori to $c-b$, and keeping the remaining fields as in Eq.~\eqref{eq:2d_ansatz}. Substituting into the momentum balance~\eqref{eq:2d_mom_r}-\eqref{eq:2d_mom_theta} gives, exactly as before, $d_s=e$. Substituting instead into Eq.~\eqref{eq:elastic_rate_law}, and using $\Dt(\cdot)\simeq-V\partial_2(\cdot)$ together with the scan operator~\eqref{eq:x2_derivative_2d}, produces on the left a term of order $r^{d_s-1}$; the elastic driving term $2Gd_{ij}$, on the other hand, is of order $r^{a-1}$, since $d_{ij}$ is built from a single derivative of $v_i=r^a\widehat v_i$. Matching these two leading orders yields
\begin{equation}
 d_s=e=a .
\label{eq:elastic_ds}
\end{equation}
The plastic term $2Gd_{ij}^p=G\gammadot^p s_{ij}/\tau$ turns out to be of order $r^{(d_s-bl-c\bar n)/m}$; requiring it to remain subdominant to the elastic term at leading order requires $c\bar n/m+bl/m<1+d_s(1/m-1)$, a condition we verify a posteriori below. Substituting Eq.~\eqref{eq:elastic_ds} into the work balance~\eqref{eq:elastic_work}, whose left side is of order $r^{c-1}$ just as in the rigid-viscoplastic case, and whose right side is now of order $r^{d_s(1+1/m)-bl/m-c\bar n/m}$, gives
\begin{equation}
 c=\frac{m+b(m+1-l)}{m+\bar n} .
\label{eq:elastic_c}
\end{equation}
For the Fourier line source in particular, $a=b=0$, and consequently
\begin{equation}
 d_s=e=a=0,
 \qquad
 c=\frac{m}{m+\bar n} .
\label{eq:elastic_2d_exponents}
\end{equation}
Both exponents change character relative to the rigid-viscoplastic reduction~\eqref{eq:2d_fourier_exponents}, $d=e=c=-(n+1)m$, and the change is qualitative rather than merely numerical: the stress and pressure amplitudes are now $O(1)$ rather than singular as $r\to0$, and the plastic work vanishes at the source, $c>0$, rather than diverging there. This amounts to a genuine regularization of the near-source mechanical fields. Note that the plastic-work exponent~\eqref{eq:elastic_c} depends on the material, and reduces to $c=1$ only in the limit $\bar n\to0$ of no strain hardening. The subdominance condition, on the other hand, fails for a point source: with $b<0$, $d_s=b$ and the exponent~\eqref{eq:elastic_c}, its left-hand side exceeds its right-hand side for the three materials of Table~\ref{tab:material_constants} (for Pure Al, $0.63$ against $-1.04$). This is consistent with the length $r_e$ of Section~\ref{sec:residual_march}: the ratio of the elastic term to the transport term scales as $(r/r_e)^{a-d}$, so that near a point source, where $d>a$, the plastic term dominates and the rigid-viscoplastic solution is recovered, whereas near a line source, where $d-a=c<0$, elasticity dominates. The rigid-viscoplastic solution of Section~\ref{sec:2d} then describes an intermediate region, $r\gg r_e$, and the exponents~\eqref{eq:elastic_2d_exponents} the region closer to the source.

\subsection{The angular system, and a ray-degeneracy}

With $d_s=e=a=0$ in hand, the momentum equations~\eqref{eq:2d_ang_mom_r}--\eqref{eq:2d_ang_mom_theta} specialize to
\begin{equation}
 \widehat s_{rr}+\widehat s_{r\theta}'-\widehat s_{\theta\theta}=0,
 \qquad
 2\widehat s_{r\theta}+\widehat s_{\theta\theta}'+\widehat P'=0 ;
\label{eq:elastic_mom}
\end{equation}
where, because $e=0$, pressure drops out of the radial equation entirely, and $\widehat P$ is instead fixed, up to an additive constant, by integrating the second equation alone. The out-of-plane rate, in particular, is fixed by the kinematic constraint, $\widehat d_{zz}=-\tfrac13\widehat D_{kk}=-\tfrac13\sin\theta$, whether or not the logarithmic translation of Eq.~\eqref{eq:2d_log_velocity} is present, since the latter modifies only the in-plane rates; this identity is purely kinematic and does not depend on the constitutive law. The hypoelastic rate law~\eqref{eq:elastic_rate_law} then becomes, at leading order,
\begin{equation}
 -\widehat s_{ij}'\cos\theta=2G\left(\widehat d_{ij}-\widehat d_{ij}^p\right) .
\label{eq:elastic_angular_rate}
\end{equation}
If we drop the subdominant plastic term and integrate the out-of-plane component in closed form, using $\widehat d_{zz}=-\tfrac13\sin\theta$, we obtain
\begin{equation}
 \widehat s_{zz}(\theta)=\widehat s_{zz}(\theta_0)-\frac{2G}{3}\ln\left|\frac{\cos\theta}{\cos\theta_0}\right| ,
\label{eq:elastic_log_singularity}
\end{equation}
which diverges logarithmically as $\theta\to\pm\pi/2$ at \emph{both} free-surface rays, and not
only at the trailing one, as was the case for $\widehat w$. This is a much milder singularity than
the endpoint power-law singularity of $\widehat w$ obtained in \S\ref{subsec:angular_solution_2d},
but it is a singularity nonetheless, and, inconveniently, it sits exactly where the free-surface
traction condition $\widehat s_{\theta\theta}+\widehat P=0$, $\widehat s_{r\theta}=0$ must hold. The
two requirements (a diverging leading-order elastic response, and an exactly traction-free surface) can only be reconciled by a boundary layer in which the dropped plastic term is restored; working out that layer in detail lies beyond the present scope.

To summarize, promoting the deviatoric stress to an independently evolving field regularizes the
near-source stress and plastic work, but it does not dispense with singular behavior altogether: in
the rigid-viscoplastic problem of the main text, the plastic work is singular at the trailing ray
alone, with a power-law envelope, and the stresses inherit from it a weak singularity
(Section~\ref{subsec:angular_solution_2d}), whereas the elastic reformulation develops a milder,
logarithmic singularity in $\widehat s_{ij}$ at \emph{both} free-surface rays
(Eq.~\eqref{eq:elastic_log_singularity}). A numerical solution of the angular
problem~\eqref{eq:elastic_mom}--\eqref{eq:elastic_angular_rate} would therefore require a singular
basis for $\widehat s_{ij}$ at $\theta=\pm\pi/2$ (logarithmic, rather than power-law) built by the same reasoning as Eq.~\eqref{eq:3d_envelopes}, or an explicit boundary-layer analysis near the rays. It must also retain the logarithmic translation~\eqref{eq:2d_log_velocity}, without which, as shown in Section~\ref{subsec:angular_solution_2d}, the traction-free conditions cannot be met on both rays even in the rigid-viscoplastic limit. We leave this for future work.

\section{Supplementary material: tabulated angular solutions}
\label{app:tables}

The angular functions of Sections~\ref{sec:3d} and~\ref{sec:2d} are collected here in tabular
form, so that they can be used as a benchmark, or as the inner solution of a matched expansion,
without solving the angular problems again. All the entries are dimensionless, with
$V=\alpha=A=1$ in three dimensions and $\alpha VG_0=1$ in two; the dimensional fields follow from
the scalings listed at the end of \S\ref{subsec:numerical_angular_solution_3d}, that is,
$v_i=\lambda r^a\widehat v_i$, $w=Wr^c\widehat w$, $s_{ij}=Sr^d\widehat s_{ij}$ and
$P=Sr^e\widehat P$, with the exponents of Table~\ref{tab:exponents}.

Tables~\ref{tab:tabulated_3d_al}-\ref{tab:tabulated_3d_cu} list the three-dimensional solution on
the scan plane $x_3=0$, which is the section shown in Figs.~\ref{fig:3d_angular_kinematics}
and~\ref{fig:3d_angular_stresses}, for the three materials of Table~\ref{tab:material_constants}. 
The fields are tabulated through their regular parts, that is, with the envelopes of
Eq.~\eqref{eq:3d_envelopes} divided out, since both the plastic work and the stress diverge at the
trailing point $\mathcal P_-$. The leading and trailing points lie on the free surface, and the
entries there measure the accuracy of the solution: $\widetilde\sigma_{11}$ and
$\widetilde\sigma_{12}$, which must vanish by Eq.~\eqref{eq:3d_free_surface_bc}, are there at most
$3\times10^{-2}$ and $5\times10^{-4}$ in absolute value, against stresses of order one. The scan
plane does not exhaust the solution, which depends on $\vartheta$ as well; its essential
off-plane feature is the direction dependence of the wake amplitude, listed in
Table~\ref{tab:tabulated_wake}, and the complete angular dependence is recovered by evaluating the
expansion~\eqref{eq:3d_basis} with the coefficients computed by the solver.
Table~\ref{tab:tabulated_2d} lists, in the same format, the closed-form two-dimensional solution
of \S\ref{subsec:angular_solution_2d}, which is the function plotted in
Fig.~\ref{fig:2d_angular_fields}. All the tables are generated by the program
\texttt{tabulate\_solutions.py} of the supplementary material.

\begin{table}[tp]
\centering
\caption{Regular parts of the three-dimensional angular solution on the scan plane $x_3=0$ for Pure Al, as functions of the angle $\theta_s=\pi/2-\psi$ from the depth axis, in degrees, with $\theta_s<0$ behind the source and $\theta_s=\mp90^\circ$ at the trailing and leading points. The entries are $\widehat w\cos^{|c|}(\psi/2)$, the velocity components, and the pressure and the stress without the envelope $\cos^{-\kappa}(\psi/2)$ of Eq.~\eqref{eq:3d_envelopes}; $\widehat T=1$, and $\widehat v_3$, $\widetilde\sigma_{13}$ and $\widetilde\sigma_{23}$ vanish on this plane by symmetry. Dimensionless units, $V=\alpha=A=1$; resolution $(N,M)=(20,10)$.}%
\label{tab:tabulated_3d_al}
\footnotesize
\begin{tabular}{@{}rrrrrrrrr@{}}
\toprule
$\theta_s$ & $\widehat w\cos^{|c|}\frac{\psi}{2}$ & $\widehat v_1$ & $\widehat v_2$ & $\widetilde P$ & $\widetilde\sigma_{11}$ & $\widetilde\sigma_{22}$ & $\widetilde\sigma_{12}$ & $\widetilde\sigma_{33}$ \\
\midrule
-90 & 0.173 & 0.376 & -0.238 & 0.473 & -0.004 & 1.070 & 0.000 & 0.353 \\
-80 & 0.163 & 0.327 & -0.273 & 0.617 & 0.018 & 0.732 & 0.239 & 1.100 \\
-70 & 0.148 & 0.277 & -0.290 & 0.697 & 0.082 & 0.735 & 0.253 & 1.273 \\
-60 & 0.133 & 0.228 & -0.298 & 0.810 & 0.188 & 0.825 & 0.193 & 1.416 \\
-50 & 0.120 & 0.182 & -0.304 & 0.881 & 0.297 & 0.850 & 0.139 & 1.497 \\
-40 & 0.112 & 0.140 & -0.309 & 0.886 & 0.370 & 0.800 & 0.124 & 1.487 \\
-30 & 0.108 & 0.103 & -0.314 & 0.806 & 0.365 & 0.686 & 0.158 & 1.368 \\
-20 & 0.107 & 0.068 & -0.317 & 0.635 & 0.260 & 0.532 & 0.216 & 1.112 \\
-10 & 0.110 & 0.034 & -0.319 & 0.363 & 0.079 & 0.312 & 0.287 & 0.697 \\
0 & 0.117 & -0.001 & -0.319 & -0.011 & -0.005 & 0.012 & 0.315 & -0.038 \\
10 & 0.125 & -0.036 & -0.318 & -0.366 & -0.082 & -0.282 & 0.278 & -0.735 \\
20 & 0.134 & -0.069 & -0.316 & -0.626 & -0.252 & -0.498 & 0.206 & -1.127 \\
30 & 0.141 & -0.104 & -0.313 & -0.800 & -0.358 & -0.660 & 0.144 & -1.383 \\
40 & 0.147 & -0.142 & -0.307 & -0.880 & -0.360 & -0.780 & 0.111 & -1.498 \\
50 & 0.148 & -0.184 & -0.301 & -0.879 & -0.288 & -0.840 & 0.125 & -1.510 \\
60 & 0.141 & -0.230 & -0.295 & -0.807 & -0.179 & -0.822 & 0.180 & -1.421 \\
70 & 0.121 & -0.279 & -0.286 & -0.701 & -0.078 & -0.746 & 0.236 & -1.278 \\
80 & 0.089 & -0.330 & -0.269 & -0.615 & -0.013 & -0.743 & 0.225 & -1.090 \\
90 & 0.081 & -0.380 & -0.234 & -0.503 & 0.000 & -1.077 & 0.000 & -0.431 \\
\bottomrule
\end{tabular}
\end{table}

\begin{table}[tp]
\centering
\caption{Regular parts of the three-dimensional angular solution on the scan plane $x_3=0$ for Iron, as functions of the angle $\theta_s=\pi/2-\psi$ from the depth axis, in degrees, with $\theta_s<0$ behind the source and $\theta_s=\mp90^\circ$ at the trailing and leading points. The entries are $\widehat w\cos^{|c|}(\psi/2)$, the velocity components, and the pressure and the stress without the envelope $\cos^{-\kappa}(\psi/2)$ of Eq.~\eqref{eq:3d_envelopes}; $\widehat T=1$, and $\widehat v_3$, $\widetilde\sigma_{13}$ and $\widetilde\sigma_{23}$ vanish on this plane by symmetry. Dimensionless units, $V=\alpha=A=1$; resolution $(N,M)=(20,10)$.}%
\label{tab:tabulated_3d_iron}
\footnotesize
\begin{tabular}{@{}rrrrrrrrr@{}}
\toprule
$\theta_s$ & $\widehat w\cos^{|c|}\frac{\psi}{2}$ & $\widehat v_1$ & $\widehat v_2$ & $\widetilde P$ & $\widetilde\sigma_{11}$ & $\widetilde\sigma_{22}$ & $\widetilde\sigma_{12}$ & $\widetilde\sigma_{33}$ \\
\midrule
-90 & 0.661 & 0.807 & -0.042 & 0.886 & -0.031 & 1.877 & 0.000 & 0.813 \\
-80 & 0.634 & 0.656 & -0.214 & 0.891 & 0.003 & 1.088 & 0.434 & 1.582 \\
-70 & 0.594 & 0.534 & -0.286 & 0.927 & 0.142 & 0.917 & 0.542 & 1.721 \\
-60 & 0.548 & 0.423 & -0.314 & 1.143 & 0.364 & 1.088 & 0.485 & 1.977 \\
-50 & 0.510 & 0.326 & -0.331 & 1.304 & 0.580 & 1.169 & 0.425 & 2.162 \\
-40 & 0.484 & 0.243 & -0.348 & 1.339 & 0.722 & 1.110 & 0.421 & 2.185 \\
-30 & 0.470 & 0.173 & -0.363 & 1.217 & 0.732 & 0.930 & 0.486 & 1.991 \\
-20 & 0.467 & 0.113 & -0.375 & 0.943 & 0.590 & 0.673 & 0.592 & 1.565 \\
-10 & 0.477 & 0.057 & -0.382 & 0.529 & 0.309 & 0.371 & 0.699 & 0.907 \\
0 & 0.501 & -0.001 & -0.383 & 0.023 & 0.025 & 0.040 & 0.745 & 0.004 \\
10 & 0.535 & -0.058 & -0.380 & -0.478 & -0.251 & -0.294 & 0.696 & -0.889 \\
20 & 0.573 & -0.114 & -0.372 & -0.909 & -0.547 & -0.611 & 0.581 & -1.570 \\
30 & 0.615 & -0.175 & -0.358 & -1.203 & -0.702 & -0.891 & 0.471 & -2.017 \\
40 & 0.658 & -0.245 & -0.341 & -1.352 & -0.709 & -1.108 & 0.401 & -2.240 \\
50 & 0.696 & -0.329 & -0.321 & -1.349 & -0.589 & -1.208 & 0.399 & -2.250 \\
60 & 0.714 & -0.428 & -0.299 & -1.215 & -0.387 & -1.173 & 0.455 & -2.084 \\
70 & 0.688 & -0.543 & -0.267 & -1.031 & -0.182 & -1.060 & 0.503 & -1.850 \\
80 & 0.649 & -0.674 & -0.191 & -0.993 & -0.039 & -1.250 & 0.398 & -1.690 \\
90 & 0.853 & -0.839 & -0.016 & -1.044 & 0.000 & -2.013 & 0.000 & -1.120 \\
\bottomrule
\end{tabular}
\end{table}

\begin{table}[tp]
\centering
\caption{Regular parts of the three-dimensional angular solution on the scan plane $x_3=0$ for OFHC Cu, as functions of the angle $\theta_s=\pi/2-\psi$ from the depth axis, in degrees, with $\theta_s<0$ behind the source and $\theta_s=\mp90^\circ$ at the trailing and leading points. The entries are $\widehat w\cos^{|c|}(\psi/2)$, the velocity components, and the pressure and the stress without the envelope $\cos^{-\kappa}(\psi/2)$ of Eq.~\eqref{eq:3d_envelopes}; $\widehat T=1$, and $\widehat v_3$, $\widetilde\sigma_{13}$ and $\widetilde\sigma_{23}$ vanish on this plane by symmetry. Dimensionless units, $V=\alpha=A=1$; resolution $(N,M)=(20,10)$.}%
\label{tab:tabulated_3d_cu}
\footnotesize
\begin{tabular}{@{}rrrrrrrrr@{}}
\toprule
$\theta_s$ & $\widehat w\cos^{|c|}\frac{\psi}{2}$ & $\widehat v_1$ & $\widehat v_2$ & $\widetilde P$ & $\widetilde\sigma_{11}$ & $\widetilde\sigma_{22}$ & $\widetilde\sigma_{12}$ & $\widetilde\sigma_{33}$ \\
\midrule
-90 & 0.302 & 0.564 & -0.142 & 0.795 & 0.001 & 1.662 & 0.000 & 0.722 \\
-80 & 0.290 & 0.476 & -0.223 & 0.875 & 0.016 & 1.141 & 0.313 & 1.467 \\
-70 & 0.271 & 0.396 & -0.262 & 0.907 & 0.096 & 0.989 & 0.383 & 1.637 \\
-60 & 0.248 & 0.321 & -0.281 & 1.046 & 0.239 & 1.074 & 0.326 & 1.825 \\
-50 & 0.229 & 0.253 & -0.294 & 1.147 & 0.388 & 1.095 & 0.269 & 1.957 \\
-40 & 0.216 & 0.193 & -0.306 & 1.155 & 0.487 & 1.014 & 0.262 & 1.965 \\
-30 & 0.208 & 0.140 & -0.316 & 1.045 & 0.483 & 0.843 & 0.322 & 1.809 \\
-20 & 0.207 & 0.093 & -0.323 & 0.814 & 0.351 & 0.625 & 0.417 & 1.464 \\
-10 & 0.213 & 0.048 & -0.326 & 0.472 & 0.135 & 0.353 & 0.523 & 0.927 \\
0 & 0.227 & 0.000 & -0.327 & -0.002 & -0.006 & 0.000 & 0.578 & -0.001 \\
10 & 0.247 & -0.048 & -0.326 & -0.471 & -0.135 & -0.353 & 0.525 & -0.924 \\
20 & 0.266 & -0.093 & -0.323 & -0.815 & -0.352 & -0.626 & 0.416 & -1.467 \\
30 & 0.285 & -0.140 & -0.316 & -1.043 & -0.481 & -0.842 & 0.322 & -1.807 \\
40 & 0.303 & -0.193 & -0.306 & -1.156 & -0.489 & -1.015 & 0.262 & -1.965 \\
50 & 0.315 & -0.253 & -0.294 & -1.147 & -0.388 & -1.095 & 0.269 & -1.958 \\
60 & 0.313 & -0.321 & -0.281 & -1.045 & -0.238 & -1.074 & 0.326 & -1.823 \\
70 & 0.286 & -0.396 & -0.262 & -0.907 & -0.096 & -0.987 & 0.383 & -1.638 \\
80 & 0.245 & -0.476 & -0.223 & -0.875 & -0.016 & -1.143 & 0.312 & -1.468 \\
90 & 0.283 & -0.564 & -0.142 & -0.795 & 0.000 & -1.662 & 0.000 & -0.723 \\
\bottomrule
\end{tabular}
\end{table}

\begin{table}[tp]
\centering
\caption{Amplitude of the plastic-work singularity at the trailing point, $\bar K(\vartheta)=\lim_{\psi\to\pi}\widehat w\cos^{|c|}(\psi/2)$, as a function of the direction $\vartheta$ of approach, in degrees from the scan plane ($\vartheta=90^\circ$ on the free surface), normalized with its value on the scan plane, which is listed in the last column. This is the function plotted in Fig.~\ref{fig:wake_amplitude}.}%
\label{tab:tabulated_wake}
\small
\begin{tabular}{@{}lrrrrrrrr@{}}
\toprule
Material & $0^\circ$ & $15^\circ$ & $30^\circ$ & $45^\circ$ & $60^\circ$ & $75^\circ$ & $90^\circ$ & $\bar K(0)$ \\
\midrule
Pure Al & 1.000 & 1.065 & 1.251 & 1.464 & 1.665 & 2.006 & 2.990 & 0.1735 \\
Iron & 1.000 & 1.017 & 1.065 & 1.129 & 1.185 & 1.354 & 2.307 & 0.6611 \\
OFHC Cu & 1.000 & 1.046 & 1.173 & 1.327 & 1.462 & 1.787 & 2.771 & 0.3019 \\
\bottomrule
\end{tabular}
\end{table}

\begin{table}[tp]
\centering
\caption{Regular parts of the closed-form two-dimensional angular solution, Eqs.~\eqref{eq:2d_exact_velocity}-\eqref{eq:2d_exact_work}, as functions of the angle $\theta$ in degrees, with $\theta=0$ along the depth axis and $\theta=\mp90^\circ$ on the free surface behind and ahead of the source. The in-plane stresses vanish identically, and $\widehat v_2=0$ apart from the logarithmic translation of Eq.~\eqref{eq:2d_exact_velocity}. Dimensionless units, $\alpha VG_0=1$. The regular part of the plastic work vanishes at the leading ray, where $\widehat w$ itself is bounded; the stress reaches that ray only through the factor $\cos^{\kappa}\theta$, with $\kappa\le0.017$, so that $\widehat\sigma_{33}$ remains finite there and equals $-\sqrt3\,\widehat\tau$, as the entry for OFHC Cu, for which $\kappa=0$, shows.}%
\label{tab:tabulated_2d}
\footnotesize
\begin{tabular}{@{}rrrrrrrr@{}}
\toprule
 & \multicolumn{2}{c}{Pure Al} & \multicolumn{2}{c}{Iron} & \multicolumn{2}{c}{OFHC Cu} & \\
\cmidrule(lr){2-3}\cmidrule(lr){4-5}\cmidrule(lr){6-7}
$\theta$ & $\widehat w\cos^{|c|}\theta$ & $\widehat\sigma_{33}\cos^{\kappa}\theta$ & $\widehat w\cos^{|c|}\theta$ & $\widehat\sigma_{33}\cos^{\kappa}\theta$ & $\widehat w\cos^{|c|}\theta$ & $\widehat\sigma_{33}\cos^{\kappa}\theta$ & $\widehat v_1$ \\
\midrule
-90 & 3.9181 & 1.5877 & 5.3602 & 1.7700 & 5.0990 & 1.5518 & 0.7854 \\
-80 & 2.5929 & 1.5567 & 3.3180 & 1.6995 & 3.2772 & 1.5471 & 0.6981 \\
-70 & 2.3485 & 1.5324 & 3.0303 & 1.6717 & 3.0144 & 1.5327 & 0.6109 \\
-60 & 2.1950 & 1.4970 & 2.8546 & 1.6370 & 2.8529 & 1.5078 & 0.5236 \\
-50 & 2.0881 & 1.4483 & 2.7337 & 1.5919 & 2.7414 & 1.4713 & 0.4363 \\
-40 & 2.0122 & 1.3832 & 2.6484 & 1.5332 & 2.6624 & 1.4206 & 0.3491 \\
-30 & 1.9600 & 1.2964 & 2.5896 & 1.4555 & 2.6079 & 1.3510 & 0.2618 \\
-20 & 1.9270 & 1.1764 & 2.5521 & 1.3475 & 2.5730 & 1.2522 & 0.1745 \\
-10 & 1.9100 & 0.9900 & 2.5322 & 1.1760 & 2.5546 & 1.0934 & 0.0873 \\
0 & 1.9055 & 0.0000 & 2.5268 & 0.0000 & 2.5495 & 0.0000 & 0.0000 \\
10 & 1.9010 & -0.9899 & 2.5213 & -1.1756 & 2.5444 & -1.0934 & -0.0873 \\
20 & 1.8840 & -1.1754 & 2.5015 & -1.3454 & 2.5260 & -1.2522 & -0.1745 \\
30 & 1.8510 & -1.2936 & 2.4640 & -1.4499 & 2.4911 & -1.3510 & -0.2618 \\
40 & 1.7990 & -1.3773 & 2.4055 & -1.5217 & 2.4366 & -1.4206 & -0.3491 \\
50 & 1.7236 & -1.4377 & 2.3211 & -1.5716 & 2.3577 & -1.4713 & -0.4363 \\
60 & 1.6177 & -1.4796 & 2.2023 & -1.6040 & 2.2461 & -1.5078 & -0.5236 \\
70 & 1.4665 & -1.5049 & 2.0310 & -1.6201 & 2.0846 & -1.5327 & -0.6109 \\
80 & 1.2277 & -1.5125 & 1.7547 & -1.6168 & 1.8218 & -1.5471 & -0.6981 \\
90 & 0.0000 & 0.0000 & 0.0000 & 0.0000 & 0.0000 & -1.5518 & -0.7854 \\
\bottomrule
\end{tabular}
\end{table}

\end{document}